\documentclass{aa}

\usepackage{graphicx}
\usepackage{txfonts}
\usepackage{subcaption}
\usepackage{lscape}             
\usepackage{placeins}           
\usepackage[colorlinks=true,linkcolor=blue,citecolor=blue,urlcolor=blue]{hyperref}

\graphicspath{{figures/}}

\usepackage{caption}
\newcommand*\samethanks[1][\value{footnote}]{\footnotemark[#1]}

\usepackage{xspace} 

\newcommand{\teff}{\ensuremath{\mathrm{T}_{\mathrm{eff}}}\xspace}
\newcommand{\logg}{\ensuremath{\log g}\xspace}
\newcommand{\feh}{\ensuremath{[\mathrm{Fe}/\mathrm{H}]}\xspace}
\newcommand{\vt}{\ensuremath{v_{\mathrm{t}}}\xspace}

\begin{document}

   \title{The most metal-poor star cluster stream of the Sagittarius dwarf galaxy near the Sun}
   \titlerunning{The \textit{Vaigai} stellar stream}
   \authorrunning{A. Viswanathan \& M. McKenzie}

   \author{Akshara Viswanathan\inst{\ref{lira},\ref{uvic}}\fnmsep\thanks{Co-first authors. Both authors contributed equally to this work}
    \and Madeleine McKenzie\inst{\ref{carnegie}}\fnmsep%
  \samethanks[1]\thanks{NASA Hubble Fellow}%
}

   \institute{LIRA, Observatoire de Paris, Université PSL, Sorbonne Université, Université Paris Cité, CY Cergy Paris Université, CNRS, F-92190 Meudon, France\label{lira}
   \and
   Dept. of Physics and Astronomy, University of Victoria, P.O. Box 3055, STN CSC, Victoria BC V8W 3P6, Canada\label{uvic}
   \\\email{astroakshara97@gmail.com}
   \and The Observatories of the Carnegie Institution for Science, 813 Santa Barbara Street, Pasadena, CA 91101, USA\label{carnegie}\\\email{madeleine.l.mckenzie@gmail.com}
   }

   \date{Received \today ; accepted xxx }

  \abstract
{Stellar streams from dissolved star clusters retain the chemistry and orbits of their progenitors and the galaxies that once hosted them.}
{We confirm and characterise \textit{Vaigai} (Stream~\#17), a nearby stream candidate identified by \texttt{STREAMFINDER} in \textit{Gaia} DR3, and establish the nature and origin of its progenitor.}
{We combine high-resolution Magellan/MIKE spectroscopy of 12 candidate members with \textit{Gaia} DR3 astrometry and photometry. We use the 6D positions and velocities to derive the mean orbit of the stream, and the high-resolution spectra to derive the chemical abundances of the member stream stars}
{At 1.5\,kpc, \textit{Vaigai} is the closest known coherent stellar stream. It is very metal-poor ($\langle\mathrm{[Fe/H]}\rangle = -2.73^{+0.06}_{-0.05}$) with no resolved metallicity spread ($\sigma_{\rm [Fe/H]} \sim 0.10$\,dex), old ($12.9\pm1.1$\,Gyr) and dynamically cold ($\sigma_{\rm los} = 3.9^{+0.9}_{-0.7}$\,km\,s$^{-1}$). These properties point to a low-mass, dark-matter-free star cluster progenitor, although we detect no Na--Al variations. The stream's mean orbit, orbital pole, energy and angular momentum match those of the Sagittarius (Sgr) dwarf galaxy, and its abundances match those of very metal-poor Sgr stream stars. N-body models of Sgr place its origin in the outskirts of Sgr, stripped during one of its earliest pericentric passages.}
{\textit{Vaigai} is a disrupted satellite of a satellite: the most metal-poor star cluster yet associated with Sgr, $\sim$0.5\,dex below any of its surviving globular clusters. It is also the first spectroscopically confirmed stream from a disrupted Sgr star cluster. It suggests that the most metal-poor clusters may be disrupted preferentially.}


   \maketitle
   \nolinenumbers
\section{Introduction}\label{sec:intro}

Stellar streams are the tidal debris of dwarf galaxies and globular clusters (GCs) disrupted by the Milky Way. 
Their stars retain memories of the orbits of their progenitors, making streams sensitive probes of the Galactic potential and of the accretion history of the halo \citep[e.g.][]{2010koposov,2015kupper,2020helmi}. 
Furthermore, their chemical abundances record how the progenitors formed and evolved \citep[e.g.][]{2004gratton,2020ji}. 

Identifying the progenitor of a faint stream is not straightforward. 
Dwarf galaxies are dark-matter dominated and chemically evolved, and produce dynamically hot streams with resolved metallicity spreads \citep{2012willman,Kirby2013,2022li}. 
GCs produce cold, chemically homogeneous streams. 
Their Na--O and Mg--Al variations are the clearest chemical signature of a globular cluster origin \citep{2004gratton,2018bastian, Gratton+2019A&ARv..27....8G, MiloneMarino2022Univ....8..359M}. 
At the lowest metallicities and masses, these diagnostics blur. 
The Phoenix and C-19 streams are more metal-poor than any surviving Milky Way globular cluster \citep{2020wan,2022martin}, suggesting that the most metal-poor clusters survive mainly as streams \citep{2019Kruijssen}. 
C-19 is chemically homogeneous like a cluster, yet its stream is as dynamically hot as a dwarf galaxy stream \citep{Martin2022,2022yuan,2025viswanathan}. 
Other cold, metal-poor streams, such as AAU and ED-2, the host of the 33 M$_\odot$ black hole \textit{Gaia} BH3, are interpreted as low-mass disrupted star clusters even though a Na/Al rich stellar population has not been confirmed \citep{2020ji,2021li,2023balbinot,2024balbinot}.

The \texttt{STREAMFINDER} algorithm \citep{2018malhan} was designed to find such faint, thin structures. 
For each star, it integrates orbits consistent with the star's astrometry (and radial velocities, when available) in a model Galactic potential. 
It then counts the stars that lie within a narrow tube around that orbit and match a single-stellar-population isochrone to it. 
Stars that sit in significantly overdense tubes are flagged as likely stream members.
Applied to \textit{Gaia} DR3, it produced an atlas of 87 thin streams, 29 of which were new candidates, together with spectroscopic follow-up of radial velocities for very few bright members in these candidate streams \citep{Ibata2024}. 
One of these new candidates, Stream \#17 (New-3), lies in the solar neighbourhood. 
Its colour--magnitude diagram points to a very metal-poor population, and its predicted orbit runs close to the debris of the Sagittarius (Sgr) dwarf spheroidal (dSph) galaxy, which the Milky Way (MW) is currently disrupting \citep{1994ibata,Majewski2003}. 

In this paper, we present Magellan/Magellan Inamori Kyocera Echelle spectrograph (MIKE) spectroscopy of 12 candidate members of Stream \#17. 
Combined with \textit{Gaia} astrometry, these data provide the first detailed chemical and dynamical confirmation of the stream. 
We confirm the existence of the coherent a very metal-poor ([Fe/H] $\sim -2.7$) stream, at just $\sim$1.5\,kpc from the Sun, and find evidence that it originated from a low-mass star cluster rather than an ultra-faint dwarf (UFD) galaxy. 
We confirm its progenitor galaxy to be Sagittarius, making it the most metal-poor star cluster known to have been associated with Sgr.
We dub this stellar stream \textit{\textit{Vaigai}}, in recognition of its very low metallicity and origin in the outskirts of Sagittarius, following the tradition of naming stellar streams after rivers \citep{Shipp2018}.\footnote{\textit{Vaigai} is a river in Tamil Nadu, India. Its name is said to derive from the Tamil \textit{vai} (`Earth') and \textit{yai} (`sky'), evoking an ancient legend of a river descending from the sky to Earth. The stellar stream likewise originated far away, in Sagittarius, and now lies close to the Sun.}

The paper is organised as follows. Sect.~\ref{sec:data} describes the target selection and MIKE observations, and Sect.~\ref{sec:methods} the orbit fitting and abundance analysis. In Sect.~\ref{sec:results} we present the stellar population, orbit and chemistry of \textit{Vaigai}, and test its association with Sgr. Sect.~\ref{sec:discussion} discusses the nature of its progenitor, and Sect.~\ref{sec:conclusions} summarises our conclusions.

\section{Data}\label{sec:data}

The member candidates of \textit{Vaigai} are taken from \texttt{STREAMFINDER} \textit{Gaia} DR3. 
We use astrometric and photometric data from  \textit{Gaia} DR3 \citep{2023gaiadr3} to identify and characterise the \textit{Vaigai} stellar stream, complemented by Magellan/MIKE spectroscopy to measure their radial velocities and precision chemical abundances.

\subsection{Target selection}\label{subsec:targets}

We began with the 120 candidate members identified by \texttt{STREAMFINDER}, retaining the 46 stars with $\varpi/\sigma_\varpi > 5$ (fractional parallax uncertainties below 20\%). 
Ten of these already had radial velocities in the \texttt{STREAMFINDER} catalogue from Ultraviolet and Visual Echelle Spectrograph on the Very Large Telescope (VLT/UVES; 4 stars) and the Intermediate Dispersion Spectrograph on the Isaac Newton Telescope (INT/IDS; 6 stars), but the latter have typical uncertainties of 10--20\,km\,s$^{-1}$, while the low UVES signal-to-noise (S/N) spectra were insufficient for precise chemical abundances. 
We therefore selected 21 candidates with $G<17$ for MIKE follow-up, aiming for S/N $\gtrsim 10$ in the blue arm with approximately one hour of exposure per star. 
Four of them had existing UVES measurements, and we obtained spectra for 12 of the remaining 17 candidates during 14 hours of observing in February and November 2026. 
In addition, since the colour--magnitude diagram (CMD) of the 46 candidate members suggests a very metal-poor population (VMP, [Fe/H]$<-2$), we observed two bright, well-studied VMP turn-off stars, HD 74000 and BD+03 740, to assess the performance of our abundance analysis and provide templates for more reliable cross-correlation when deriving radial velocities. 
As no sub-giant branch (SGB) or red giant branch (RGB) candidates were identified, our sample is restricted to the main-sequence turn-off (MSTO). 
We also searched for brighter candidates within a $2\sigma$ track defined in sky position, proper motion, and distance, but found no additional (brighter) stars consistent with the stream candidates. 
Since such stars would generally be bright enough to have Gaia DR3 radial velocities and therefore be recovered by \texttt{STREAMFINDER} or integrals-of-motion (IoM) substructure searches, their absence is likely intrinsic to the stream, consistent with a faint, low-mass progenitor. 
The Gaia DR3 source IDs of the 12 observed stars are listed in Table~\ref{tab:obs}.

\subsection{Observations and data reduction}\label{subsec:reduction}

We observed these stars with the Magellan/MIKE spectrograph \citep{Bernstein2003} at Las Campanas Observatory over two runs in February and November 2026. All observations used the $0.7^{\prime\prime}\times5.0^{\prime\prime}$ slit, $2\times2$ binning and fast readout, giving $R\approx32{,}000$ (blue arm) and $R\approx28{,}000$ (red arm). Spectra were checked as they came off the CCD to ensure stream membership using the Magellan Tools\footnote{\url{https://github.com/carnegie-observatories/magellan-tools}} package. We reduced data from each run with CarPy \citep{Kelson2003}. Table \ref{tab:obs} gives details of these observations.

We use the program LESSPayne\footnote{\url{https://github.com/alexji/lesspayne}} \citep{Ji+2025ascl.soft03025J} to shift spectra to the rest frame and continuum-normalise them. Given the nature of these hot ($\sim6200 \ \mathrm{K}$), metal-poor ($\mathrm{[Fe/H]} \approx -2.5$) stars, the continuum is fairly easy to place, even for our lowest S/N stars. Subsequent chemical abundance analysis utilised a variation of the Spectroscopy Made Harder \citep[SMHR,][]{2025casey} pipeline developed for the GHOULS survey\footnote{\url{https://github.com/astroakshara/smhr-ghouls}} (McConnachie, Venn et al., submitted) which we discuss further in Section \ref{subsec:abund}.

\begin{table*}
\centering
\caption{Log of Magellan/MIKE observations of \textit{Vaigai} stream members. Coordinates and photometry are from Gaia DR3 (positions at epoch J2016.0); $G$ and $G_{\rm BP}-G_{\rm RP}$ are observed (not dereddened). Star names are the trailing digits of the Gaia DR3 \texttt{source\_id.}}
\label{tab:obs}
\footnotesize
\setlength{\tabcolsep}{4pt}
\begin{tabular}{lcccccccccc}
\hline\hline
Star & Gaia DR3 source\_id & R.A. & Decl. & $G$ & $G_{\rm BP}-G_{\rm RP}$ & UT date & $t_{\rm tot}$ & S/N & S/N & v$_{los}$\\
 & & (J2016.0) & (J2016.0) & & & & (s) & 4500\,\AA & 6500\,\AA & km s$^{-1}$ \\
\hline
5872 & 3171397705270255872 & 04:31:57.38 & $-$17:19:52.7 & 16.51 & 0.74 & 2026-11-15 & 4200 & 21 & 30 & 279.79 ± 1.08\\
2336 & 2977531196586142336 & 04:44:50.84 & $-$20:10:13.8 & 16.35 & 0.75 & 2026-11-12 & 6000 & 39 & 54 & 285.09 ± 1.03\\
4160 & 2979982008005004160 & 04:54:53.79 & $-$17:22:49.9 & 16.49 & 0.79 & 2026-11-15 & 4200 & 16 & 26 & 274.89 ± 1.15\\
3952 & 2974907349525613952 & 05:06:34.04 & $-$20:11:12.1 & 14.92 & 0.61 & 2026-11-12 & 3600 & 67 & 83 & 281.03 ± 1.05\\
9680 & 2975337911408359680 & 05:12:06.59 & $-$19:55:44.1 & 15.22 & 0.62 & 2026-11-13 & 3600 & 59 & 72 & 263.80 ± 1.07\\
1392 & 2994122139854091392 & 06:01:50.78 & $-$14:39:14.6 & 16.29 & 0.98 & 2026-02-19 & 2160 & 16 & 28 & 219.99 ± 1.04\\
 & & & & & & 2026-02-20 & & & & \\
9968 & 3019757562693619968 & 06:08:47.75 & $-$06:33:47.3 & 16.99 & 1.42 & 2026-02-20 & 2400 & 10 & 23 & 184.66 ± 1.05\\
8336 & 3019851570938318336 & 06:16:21.94 & $-$06:00:18.3 & 16.96 & 1.22 & 2026-02-19 & 3360 & 13 & 28 & 173.91 ± 1.04\\
 & & & & & & 2026-02-20 & & & & \\
5504 & 2944901677206165504 & 06:22:07.52 & $-$16:11:29.7 & 16.41 & 0.89 & 2026-02-19 & 960 & 11 & 18 & 196.07 ± 1.23\\
4608 & 2951500361880164608 & 06:25:37.72 & $-$13:48:39.3 & 16.87 & 1.02 & 2026-02-19 & 3600 & 15 & 28 & 193.10 ± 1.08\\
 & & & & & & 2026-02-20 & & & & \\
80864 & 2952417182780180864 & 06:41:26.44 & $-$13:26:09.7 & 16.98 & 1.23 & 2026-02-19 & 1200 & 4 & 10 & 171.40 ± 1.64\\
8640 & 2946758786703808640 & 06:41:52.02 & $-$16:28:46.6 & 16.84 & 1.16 & 2026-02-19 & 2400 & 10 & 21 & 186.31 ± 1.06\\
 & & & & & & 2026-02-20 & & & & \\
\hline
BD+03\,740 & 3238602707819688064 & 05:01:16.789	 & +04:06:34.68 & 9.66 & 0.629 & 2026-11-16 & 3927 & 103 & 135 & 174.52 ± 0.20 \\ 
HD\,74000  & 5709390701922940416 & 08:40:51.194	 & -16:20:50.26 & 9.53 & 0.635 & 2026-11-16 & 3000 & 136 & 176 & 205.94 $\pm$ 0.19 \\ 

\hline
\end{tabular}

\end{table*}

\subsection{Radial velocities}\label{subsec:rv}

We measured heliocentric radial velocities by fitting each spectrum with two observed templates: the metal-poor radial-velocity standards HD\,74000 ($T_{\rm eff}=6345$\,K, $\log g=4.23$, $[{\rm Fe/H}]=-2.05$) and BD+03\,740 ($T_{\rm eff}=6364$\,K, $\log g=3.90$, $[{\rm Fe/H}]=-2.75$).
Both were observed with the same setup as the science targets and are velocity-constant in \textit{Gaia} DR3 \citep{2023katz}. 
Each template was shifted to its rest frame using its \textit{Gaia} DR3 velocity, which ties our zero point to \textit{Gaia}. 
We start from a continuum normalised spectra, and mask Telluric bands, interstellar Ca\,{\sc ii} and Na\,D absorption.
The fit used seven rest-frame windows around strong features: Ca\,{\sc ii} H\&K, H$\delta$, H$\gamma$, H$\beta$, Mg\,{\sc i}\,b, H$\alpha$ and the Ca\,{\sc ii} triplet. 
In each window we shifted the template over a velocity grid in 0.25\,km\,s$^{-1}$ steps, fitted it to the target with a free linear continuum, and computed a noise-weighted $\chi^2$. 
Each window's $\chi^2$ curve was divided by its reduced $\chi^2$ (when this exceeded unity) to down-weight template mismatch. 
The curves were then summed, and the velocity is the parabola-refined minimum of the summed curve. 
Barycentric corrections were computed for the exposure midpoint with \texttt{astropy} \citep{2018astropy}.
For each template, the measurement uncertainty is the largest of three estimates: from the curvature of the summed $\chi^2$, from 100 Monte Carlo realisations of the pixel noise, and from a bootstrap over the windows.  
The adopted velocity is the mean of the velocities obtained from cross-correlation with the two RV standard stars.
The internal uncertainty is obtained by adding in quadrature the difference in RV between the cross-correlations between the two RV standard stars and the measurement uncertainty. 
The internal uncertainties range from 0.16 to 1.28\,km\,s$^{-1}$, with a median of 0.3\,km\,s$^{-1}$; the lowest S/N star, 80864 (S/N\,$\approx$\,4 at 4500\,\AA) has the largest measurement uncertainty.
Measuring each standard against the other recovers its \textit{Gaia} velocity to within $+0.32$ and $-0.40$\,km\,s$^{-1}$. 
To obtain the total uncertainties listed in Table~\ref{tab:obs}, we add in quadrature the \textit{Gaia} uncertainty of the standards (0.2\,km\,s$^{-1}$) and a 1.0\,km\,s$^{-1}$ term for exposure-to-exposure instrumental shifts in MIKE \citep[e.g.][]{2023chiti}.
The total uncertainties are 1.0--1.6\,km\,s$^{-1}$. 
Because we have only one epoch per star, we cannot identify binaries, but we will investigate the binary fraction in \textit{Vaigai} using \textit{Gaia} DR4 multi-epoch astrometry and radial velocities in future work.

\subsection{Literature comparisons}\label{subsec:lit}

To place our abundance measurements in context, we compiled a broad but non-exhaustive set of spectroscopic studies from the literature. We prioritised studies that report abundances for a wide range of elements and non-local thermodynamic equilibrium (NLTE) corrections, allowing us to use the same comparison samples across multiple diagnostics where possible. 

We split our samples of intact and disrupting substructures into four categories: GCs, ambiguous star-cluster streams, classical dSph and ultra-faint dwarfs (UFDs). We make an important clarification on our definition of GC and the difference between a classical GC and an ambiguous star cluster. In their seminal paper, \cite{Carretta+2009A&A...505..117C} state that the large scatter in Na and O variations must be fundamentally related to the mechanisms of GC formation and early evolution. Although the origin of multiple stellar populations remains an open question, we require evidence of their characteristic light-element abundance correlations or anticorrelations for a secure GC classification. These patterns reflect high-temperature hydrogen burning through the CNO, Ne--Na and Mg--Al cycles (see the review from \citealt{Gratton+2019A&ARv..27....8G} for further discussion of this nucleosynthetic fingerprint). In addition, we require $\mathrm{[Fe/H]}$ variations on the order of spectroscopic uncertainties (usually $\sigma_{[\mathrm{Fe/H}]}\approx0.05\,\mathrm{dex}$, but is heavily dependent on the signal-to-noise ratio and spectral resolution). We designate streams as `ambiguous star-cluster streams' when a GC progenitor remains viable, but the available measurements do not establish the light-element abundance patterns required for a secure GC classification.

We select the metal-poor GCs M\,92 ([Fe/H]=--2.31; \citealt{Kirby+2023ApJ...958...45K}), M\,15 ([Fe/H]=--2.37; \citealt{Sobeck2011}), NGC~2298 ([Fe/H]=--1.98; \citealt{Bandyopadhyay2025AJ....170...37B}), NGC~2419 ([Fe/H]=--2.15; \citealt{Cohen2012ApJ...760...86C}), and ESO~280-SC06 ([Fe/H]=--2.54; \citealt{Usman+2025OJAp....8E..86U}).
For star-cluster streams, whose GC origin is not confirmed by light-element variations, we use ATLAS and Aliqa~Uma (later known as a single stream, AAU, \citealt{2021li}) and Phoenix \citep{2020ji}, C-19 \citep{2026venn}, Willka~Yaku \citep{Webber2026ApJ...998..114W} and GD-1 \citep{2025zhao, Yang2026ApJ..1012L..28Y}. 
For classical dwarf spheroidals (dSph) we compare Sgr \citep{Sestito+2024A&A...689A.201S}, Sextans \citep{Roederer2023ApJ...954...55R}, Draco \citep{Cohen2009ApJ...701.1053C}, Ursa~Minor (UMi) \citep{Cohen2010ApJ...719..931C}, and classical dwarf galaxy progenitor streams, Indus and Jhelum \citep{2020ji}.
Finally, for ultra-faint dwarf galaxies and small accreted stellar systems (SASS, accreted ultra-faint dwarf galaxy remnant stars in the Milky Way halo), we use Reticulum (Ret)~II \citep{Ji+2016ApJ...830...93J}, Tucana (Tuc)~II \citep{Chiti2018ApJ...857...74C}, Carina (Car)~II and Car~III \citep{ji2020ApJ...889...27J} and the SASS samples of \citet{Andales2024MNRAS.530.4712A} and \citet{Hughes2026ApJ..1009..187H}. 
For the MW halo sample, we leverage the high-quality, homogeneous abundance sample of metal-poor stars from \cite{Yong2021MNRAS.507.4102Y}.

\section{Methods}\label{sec:methods}

In this section, we describe the methods used to fit a mean orbit to the \textit{Vaigai} stellar stream and to analyse the chemical abundances of its member stars.

\subsection{Orbit fitting}\label{subsec:orbitfit}

We fitted a single orbit to the stream members, broadly following the approach that \citet{2023woudenberg} applied to the Jhelum stellar stream. 
We first corrected the \textit{Gaia} DR3 parallaxes for the zero-point offset of \citet{2021lindegren}. 
We then converted each star's proper motions into tangential velocities using its own parallax, keeping the full parallax--proper-motion covariance, and removed the solar reflex motion from these and from the line-of-sight velocities. 
We adopt the \texttt{astropy} (v4.0) solar position and velocity. 
Positions and velocities are expressed in the great-circle frame $(\phi_1,\phi_2)$ of \citet{Ibata2024}, with pole at $(\alpha,\delta)=(254.437^\circ,-72.963^\circ)$ and $\phi_1=0$ where the great circle crosses $\alpha=82.663^\circ$.
The orbit has five parameters, defined at $\phi_1=-10^\circ$ near the middle of the stream: $\phi_2$, distance, the two tangential velocities $v_{\phi_1}$ and $v_{\phi_2}$, and the line-of-sight velocity in the Galactic standard of rest, $v_{\rm GSR}$ (i.e.\ the heliocentric line-of-sight velocity corrected for the full solar motion, $(U,V,W)_\odot=(12.9, 245.6, 7.78)$\,km\,s$^{-1}$). 
The orbit is integrated forwards and backwards for 20\,Myr with \textsc{agama} \citep{2019vasiliev}. This is long enough to cover the observed stream, and short enough that the fit depends only weakly on the assumed Galactic potential. 
For the potential we use \texttt{MWPotential2014} from \citet{2015bovy}.
At each star's $\phi_1$, the orbit predicts $\phi_2$, parallax, $v_{\phi_1}$, $v_{\phi_2}$ and $v_{\rm GSR}$. We compare these with the data using a Gaussian likelihood that includes the observational uncertainties and covariances. 
Each observable also has a free intrinsic dispersion added in quadrature, which represents the width, depth and internal velocity dispersion of the stream. We sampled the ten parameters with \texttt{emcee} \citep{2013Foreman-Mackey}, with flat priors, 64 walkers and 15\,000 steps.
Our adopted fit uses the 16 members with line-of-sight velocities: 12 from MIKE and four from UVES. 
Adding the remaining 30 members, which have only \textit{Gaia} astrometry, does not significantly change the fits. 

\subsection{Stellar parameters}\label{subsec:params}

Effective temperatures and surface gravities were derived photometrically from Gaia DR3. 
The photometry is dereddened as $X_0 = X - k_X A_0$ for $X \in \{G, BP, RP\}$, with $A_0 = 3.1 \times 0.86\,E(B-V)_{\rm SFD}$, using the \citet{1998schelgel} map with the recalibration of \citet{2011schlafly}. 
The coefficients $k_X$ are the Gaia (E)DR3 extinction coefficients, polynomials in $(BP-RP)_0$ and $A_0$ \citep{2012bressan, 2021riello}. 
For our members these give $A_G \simeq 2.37\,E(B-V)_{\rm SFD}$ and $E(BP-RP) \simeq 1.14\,E(B-V)_{\rm SFD}$.
Effective temperatures were computed from $(BP-RP)_0$ with the colour--$T_{\rm eff}$--[Fe/H] relations of \citet{2021Mucciarelli}, using the dwarf or giant calibration according to $\log g$. 
$\log g$ was obtained from the Stefan--Boltzmann relation, with the bolometric correction of \citet{2018Andrae}, an assumed mass of $0.8\,{\rm M_\odot}$, and distances from the Gaia parallaxes corrected for the zero-point offset of \citet{2021lindegren}. 
$T_{\rm eff}$ and $\log g$ were iterated to convergence in a Monte Carlo scheme that propagates the colour (0.05\,mag), metallicity (0.5\,dex) and distance uncertainties; the quoted errors are the standard deviations of the resulting distributions \citep[e.g.][]{2017venn}.  

We determined microturbulence (\vt) using the relation in \cite{Sitnova2015ApJ...808..148S}, suitable for metal-poor main-sequence stars. However, we extrapolate 0.1 dex beyond the grid edge of this relation in \feh. With \teff and \logg fixed, this has a negligible effect on the overall \feh abundance, and \vt remains consistent with other relations (e.g., those noted in \citealt{Baratella2020A&A...634A..34B, Buder2021MNRAS.506..150B}).

We hold \teff, \logg and \vt fixed and assign \feh based on \ion{Fe}{i} lines. 
Although it is best practice to do this with \ion{Fe}{ii} lines which are less sensitive to departures from LTE, many stars in our sample have only two to three \ion{Fe}{ii} lines, and are too sensitive to small-number statistics. 
The slight negative trend of \ion{Fe}{i} abundance with excitation potential is the expected 1D LTE signature at photometric temperatures, and is minimised by a 3D non-LTE analysis \citep{Amarsi2016MNRAS.463.1518A, Amarsi2022A&A...668A..68A}. However, enforcing excitation balance would bias our \teff \citep{Frebel2013ApJ...769...57F, Mucciarelli2020A&A...640A..87M}.

The adopted E(B-V) value is especially important because of \textit{Vaigai}'s on-sky proximity to the highly extincted Galactic disc, and the Orion dust ring (\citealt{2015schlafly}, see also the top panel of Figure \ref{fig:6d-meanorbit}).
Therefore, we tested several extinction maps \citep{2019green, Lallement2022A&A...661A.147L, 2022vergely, 2023delchambre}, which infer $T_{\rm eff}$ differing by up to $\sim$1000\,K for the low-latitude members. 
An approximate extinction-independent spectroscopic $T_{\rm eff}$ from the H$\alpha$ line rules out the Bayestar 3D \citet{2019green} and Gaia TGE maps, and the G-Tomo maps \citep{Lallement2022A&A...661A.147L, 2022vergely} yield worse excitation and ionisation balance than \citet{2011schlafly}, whose values we adopt, out of an abundance of caution and to ensure consistency with other literature values. 
For 6 of the 12 MIKE stars the $T_{\rm eff}$ from \citet{2011schlafly} and \citet{2022vergely} agree within the uncertainties where the extinction is low (b<-20$^\circ$); the stellar parameters and chemical abundances of the remaining six should be treated with caution: five (8336, 5504, 4608, 80864 and 8640) for which the dustmaps disagree, and 9968, for which both maps agree but give a high extinction correction ($E(B-V)>0.5$).


Our adopted stellar parameters, along with the adopted $\mathrm{E(B-V)}$ values are listed in Table~\ref{tab:params}.

\begin{table}
\centering
\caption{Stellar parameters of \textit{Vaigai} stream stars listed in Table~\ref{tab:obs}, and of the two reference stars. $T_{\rm eff}$ and $\log g$ are photometric. [Fe/H] is the mean Fe\,\textsc{i} abundance; its uncertainty includes the propagated stellar-parameter uncertainties following \citet{2020ji}. For a discussion on the reference star stellar parameters see Appendix~\ref{subsec:references_stars}.}
\label{tab:params}
\footnotesize
\setlength{\tabcolsep}{3pt}
\begin{tabular}{cccccc}
\hline\hline
Star & E(B-V) & $T_{\rm eff}$ & $\log g$ & [Fe/H] & $v_{\rm t}^{b}$ \\
 & & (K) & (cgs) & & (km\,s$^{-1}$) \\
\hline
1392  & 0.251 & $6255\pm222$ & $4.59\pm0.06$ & $-2.63\pm0.14$ & 1.16 \\
9968  & 0.567 & $6165\pm216$ & $4.52\pm0.09$ & $-2.67\pm0.16$ & 1.15 \\
8336  & 0.429 & $6209\pm218$ & $4.53\pm0.10$ & $-2.53\pm0.16$ & 1.17 \\
5504  & 0.184 & $6254\pm223$ & $4.47\pm0.09$ & $-2.64\pm0.18$ & 1.22 \\
4608  & 0.255 & $6083\pm208$ & $4.79\pm0.08$ & $-2.50\pm0.15$ & 1.00 \\
80864 & 0.382 & $5900\pm198$ & $4.23\pm0.14$ & --$^{a}$       & --$^{a}$ \\
8640  & 0.387 & $6248\pm225$ & $4.37\pm0.12$ & $-2.53\pm0.18$ & 1.27 \\
3952  & 0.033 & $6535\pm271$ & $4.21\pm0.04$ & $-2.85\pm0.15$ & 1.47 \\
2336  & 0.033 & $5959\pm199$ & $4.51\pm0.08$ & $-2.94\pm0.11$ & 1.01 \\
4160  & 0.057 & $5962\pm200$ & $4.66\pm0.08$ & $-2.68\pm0.15$ & 0.97 \\
5872  & 0.030 & $6002\pm203$ & $4.58\pm0.09$ & $-2.84\pm0.13$ & 1.03 \\
9680  & 0.035 & $6557\pm263$ & $4.28\pm0.05$ & $-2.93\pm0.13$ & 1.44 \\
\hline
{\scriptsize BD+03\,740} & 0.019 & $6364\pm100$ & $3.90\pm0.10$ & $-2.75\pm0.07$ & 1.52 \\
{\scriptsize HD\,74000}  & 0.016 & $6345\pm100$ & $4.23\pm0.10$ & $-2.05\pm0.06$ & 1.41 \\
\hline
\end{tabular}
\par\vspace{2pt}
\raggedright
{\footnotesize $^{a}$\,The S/N of 80864's spectra is too low (S/N\,$\approx$\,4 and 10 in the blue and red arms) for an abundance analysis. Its photometric parameters are listed for completeness.\\
$^{b}$\,An uncertainty of 0.2\,km\,s$^{-1}$ is adopted for $v_{\rm t}$ for all stars.\par}
\end{table}

\subsection{Line lists and chemical abundance analysis}\label{subsec:abund}

We performed a standard abundance analysis with the 2017 version of the 1D LTE radiative transfer code MOOG, which includes scattering \citep{Sneden1973,Sobeck2011} and the ATLAS model atmospheres \citep{Castelli2003}. 
We used an updated version of the analysis code SMHR \citep[first described in][see subsection \ref{subsec:nlte} about the updates made to SMHR]{Casey2014} to measure equivalent widths (EWs) and, where necessary, to derive abundances from spectral synthesis for Na, Mg, Al, Si, Ca, Sc, Ti, Cr, Mn, Sr and Ba. 
We adopt \cite{Asplund2009ARA&A..47..481A} solar abundances, as is the default in SMHR. 

Unlike most chemical abundance studies of stellar streams which target red giants \citep[e.g.][]{2020ji}, our sample consists of warm, unevolved stars near the main-sequence turnoff ($T_{\rm eff} \approx 5950$--6560\,K, $\log g \approx 4.2$--4.8). 
At [Fe/H] $\approx -2.7$, the high temperatures and gravities of these stars make most absorption lines considerably weaker than in red giants of the same metallicity, and the majority of the lines commonly used for metal-poor giants are undetectable in our spectra. 
We therefore constructed a dedicated line list, using the line lists of the Turn-Off PrimOrdial Stars survey \citep[TOPoS; e.g.,][]{Caffau2013, Bonifacio2015, Bonifacio2018A&A...612A..65B}, which targets extremely metal-poor turnoff stars, as our starting point. Further details about line list construction are provided in Appendix \ref{app:linelist}.

Fe abundances are derived from the EWs of up to 43 \ion{Fe}{i} lines (8--153\,m\AA) and up to six \ion{Fe}{ii} lines (9--56\,m\AA). 
Na abundances come from the \ion{Na}{i} D resonance lines (5889.95 and 5895.92\,\AA). 
Although these lines are only moderately strong in our stars (EW $\approx$ 40--120\,m\AA), we derive their abundances by synthesis to account for the line wings. 
Mg abundances combine synthesis of the \ion{Mg}{i} b triplet (5167.32, 5172.68 and 5183.60\,\AA) with EWs of up to four weaker lines (4167.27, 4702.99, 5528.40 and 8806.76\,\AA). 
We exclude the near-UV \ion{Mg}{i} triplet (3829--3838\,\AA), which lies in the wing of H9 and returns systematically low abundances in our stars. 
Ca abundances come from EWs of up to eight \ion{Ca}{i} lines (6--167\,m\AA) together with synthesis of the resonance line at 4226.73\,\AA. Al is measured by synthesis of the 3961.52\,\AA\ and 3944.01\,\AA\ resonance lines (we note, however, that 3944.01\,\AA, is blended with CH). 
Si relies on a single line, \ion{Si}{i} 3905.52\,\AA, which we synthesise. 
Similarly, Sc is derived from a single synthesised line, \ion{Sc}{ii} 4246.82\,\AA.

We measure Ti only from the ionised species, using EWs of up to nine Ti\,\textsc{ii} lines between 3913 and 4572\,\AA\ (6--61\,m\AA). 
Cr comes from EWs of the Cr\,\textsc{i} resonance triplet at 4254.35, 4274.81 and 4289.73\,\AA\ (13--70\,m\AA). 
Mn is derived by synthesis of the Mn\,\textsc{i} resonance triplet (4030.75, 4033.06 and 4034.48\,\AA), which is weak in our stars. 
This triplet requires significant NLTE corrections and underestimates abundances relative to subordinate lines \citep[e.g.][]{2008bergemann}; however, subordinate Mn\,\textsc{i} lines are not detected in our spectra, so Mn abundances rely on the resonance triplet alone. 
Sr is derived by synthesis of the two Sr\,\textsc{ii} resonance lines at 4077.71 and 4215.52\,\AA. 
Ba comes primarily from synthesis of Ba\,\textsc{ii} 4554.03\,\AA; in three stars we also detect and synthesise Ba\,\textsc{ii} 4934.08\,\AA. 
We include hyperfine structure for Al, Sc, Mn, and Ba. The Ba\,\textsc{ii} lines also include isotopic splitting, for which we adopt the $r-$process isotopic fractions of \citet{2008sneden}.

We could only derive C, N, and O abundances, along with a number of other $s-$ and $r-$process abundances, in 9680, and will save them for discussion in a forthcoming paper. Details of the specific atomic data are provided in Appendix \ref{app:linelist}.

\subsection{NLTE corrections}\label{subsec:nlte}

In metal-poor stars, low electron densities and a strong ultraviolet radiation field drive the level populations of most species away from LTE \citep[e.g.,][]{2005asplund}. 
LTE abundances can therefore be biased by up to several tenths of a dex, depending on species, line and stellar parameters \citep[e.g.][]{2005asplund}. 
We therefore extended the SMHR tool (\texttt{smhr-ghouls} version\footnote{\url{https://github.com/astroakshara/smhr-ghouls}}) to apply corrections $A({\rm X})_{\rm NLTE} = A({\rm X})_{\rm LTE} + \Delta_{\rm NLTE}$.
For each accepted line, from equivalent widths or from synthesis (evaluated at the central wavelength), $\Delta_{\rm NLTE}$ is taken from the MPIA NLTE\footnote{\url{https://nlte.mpia.de/}} \citep{NLTE_MPIA}, and the INSPECT\footnote{\url{http://www.inspect-stars.com}} database. 
Lines without a correction take their species' mean. 
NLTE Fe\,\textsc{i} and Fe\,\textsc{ii} abundances are also used in the excitation and
ionisation balance. 
Species with no line-by-line corrections use mean corrections from NLiTE\footnote{\url{https://nlite.pythonanywhere.com/}} \citep{2025Koutsouridou}, interpolated in $T_{\rm eff}$, $\log g$, [Fe/H] and LTE [X/H] and applied within the grids or extrapolated for outside the immediate grid edges. 


\section{Results}\label{sec:results}

In this section, we present the stellar population, orbits and chemical abundances of the \textit{Vaigai} stellar stream.

\subsection{Stellar populations through CMD fitting}\label{subsec:cmd}

\begin{figure}
\centering
\includegraphics[width=\hsize]{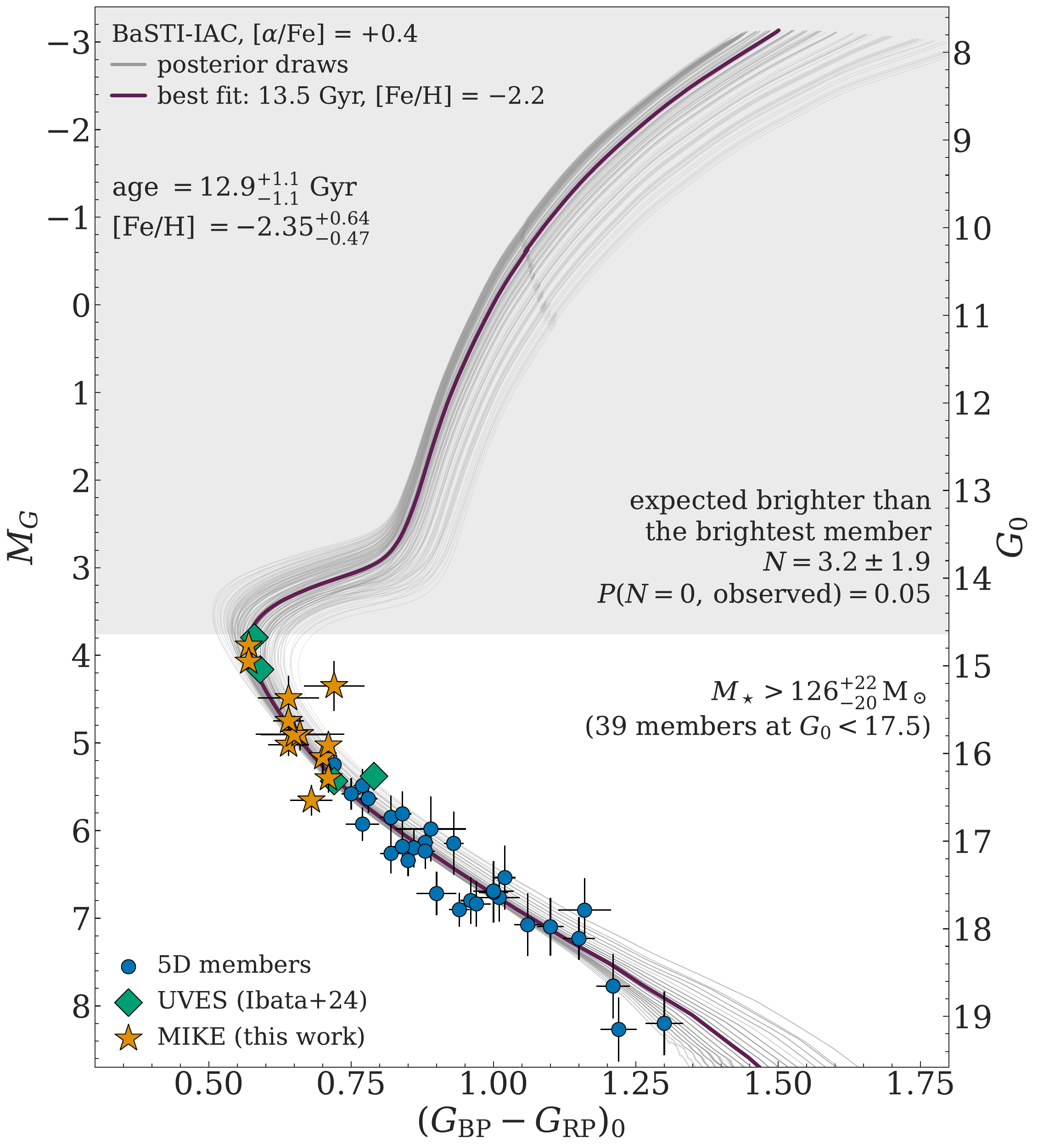}
\caption{Colour--magnitude diagram (CMD) of \textit{Vaigai} stream showing the 5D candidate members (blue circles), UVES members from \citealt{Ibata2024} (green diamonds), and MIKE targets observed in this work (orange stars). The purple curve shows the best-fitting BaSTI isochrone (13.5\,Gyr, [Fe/H]$=-2.2$), with grey curves indicating posterior draws. The CMD-based stellar mass estimate is $M_\star>126^{+22}_{-20}\,M_\odot$, inferred based on completeness at $G_0<17.5$.}
\label{fig:cmd}
\end{figure}

\textit{Vaigai} is the faintest stellar stream (in $M_V$) discovered yet. 
Its 46 members are all main-sequence and turnoff stars ($14.6 \lesssim G_0 \lesssim 20$), and it has no subgiant, red-giant or horizontal-branch members. 
It was only detected because it lies in the Solar neighbourhood, at $1.44\pm0.04$\,kpc, where \textit{Gaia} DR3 gives precise astrometry and photometry ($\sigma_G \approx 0.003$\,mag) even for its unevolved stars.
The proper motion distribution of \textit{Vaigai} is also much higher than that of the local MW halo in this region on-sky. 
At this distance any evolved member would be bright ($G_0 \lesssim 14$) and easily detected (in 6D phase space).

We fitted the age and metallicity using the CMD of the \textit{Vaigai} stream broadly following \citet{2022ruiz-lara}, using the $\alpha$-enhanced BaSTI-IAC isochrones \citep{2021pietrinferni} in the \textit{Gaia} passbands, over $-3.2 \le$\,[Fe/H]\,$\le -1.0$ and 7--15\,Gyr, with a \citet{2001kroupa} IMF. 
For each star, the likelihood of its colour given its $G_0$ is marginalised over its position along the isochrone, its parallax distance and its reddening correction. 
A single colour offset between data and models was first measured from the main-sequence stars ($M_G > 5$; $+0.003^{+0.016}_{-0.030}$\,mag), to rescale the isochrones to match our data \citep{2024gallart}. 
Age and [Fe/H] were then fitted with flat priors to the 40 members with $A_G < 0.7$, which include all four turnoff stars. 
We find an age of $12.9 \pm 1.1$\,Gyr ($>11.1$\,Gyr at 95\% confidence) and [Fe/H]\,$= -2.35^{+0.64}_{-0.47}$. 
The single best-fitting isochrone has 13.5\,Gyr and [Fe/H]\,$= -2.2$ (Figure \ref{fig:cmd}). 
Without subgiants or giants, the CMD constrains the metallicity only weakly, but the result agrees with the spectroscopic value ([Fe/H]\,$= -2.73$; subsection \ref{subsec:chem-abun}).

We estimated the stellar mass by normalising the isochrone luminosity function to the 39 \texttt{STREAMFINDER} members \citep{Ibata2024} brighter than $G_0 = 17.5$, the faint end of the range where the inferred mass is independent of the magnitude limit. 
Age and [Fe/H] were drawn from their posterior, the number of members from its Poisson posterior, and the distance modulus and depth from the zero-point corrected parallaxes. 
This gives $M_\star = 126^{+22}_{-20}$\,M$_\odot$, corresponding to $M_V \approx +0.1$. 
This is a lower limit. 
The detected members span $\sim$70$^\circ$ on the sky but only $\sim$1.8\,kpc of the stream at its pericenter (see Sect.~\ref{subsec:orbits}). 
The stream also crosses the Galactic disc ($-43^\circ \lesssim b \lesssim +26^\circ$), where high extinction and disc foreground make it very difficult to pick out metal-poor stream members in the CMD.
For this (lower limit) mass, we expect $1.8 \pm 1.4$ post-main-sequence members in the observed stretch: 0.6 subgiants, 0.9 red giants and 0.2 horizontal-branch/asymptotic giant branch (AGB) stars. 
Finding none has a probability of 18\%, so the absence of evolved stars in this region of the stream is not surprising.

\subsection{Orbital history and association to Sagittarius}\label{subsec:orbits}

\begin{figure}
\centering
\includegraphics[width=\hsize]{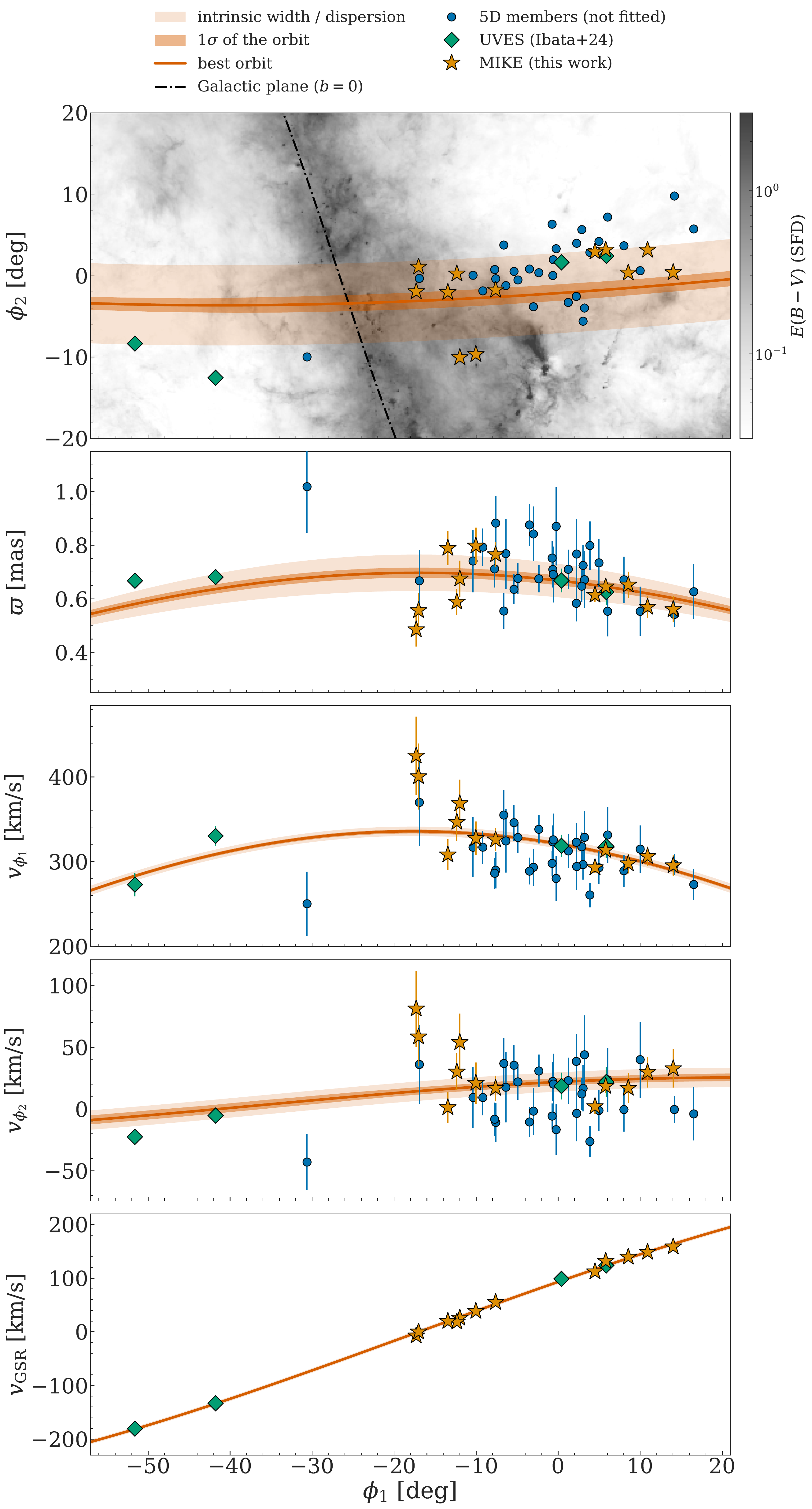}
\caption{Six-dimensional phase-space distribution of \textit{Vaigai} members in the stream-aligned coordinate system. Blue circles show 5D candidate members, green diamonds show UVES members from \texttt{STREAMFINDER}, and orange stars show MIKE targets observed in this work. The orange line and shaded regions indicate the best-fitting orbit, its $1\sigma$ uncertainty, and intrinsic spread based on width, depth, and velocity dispersion in the stream. The top panel shows the stream track overlaid on the $E(B-V)$ dust map, highlighting its passage across the Galactic plane and the highly reddened regions that hamper the identification of stream members.}
\label{fig:6d-meanorbit}
\end{figure}

Using the 6D phase-space information of the members, we fit \textit{Vaigai}'s mean orbit to characterise its present-day dynamics, and then compare that orbit with the Sagittarius dwarf galaxy and its debris and with other halo substructures to identify where the stream came from.

\subsubsection{Mean orbit and orbital properties}

Figure~\ref{fig:6d-meanorbit} shows the mean orbit, fitted to the 16 member candidates with radial velocities (12 MIKE, 4 UVES), together with the 30 member candidates with 5D astrometry, which are overlaid but not fitted. 
The orbit reproduces the stream in $\phi_2$, parallax, both tangential velocities and $v_{\rm GSR}$ over its full observed extent ($-52^\circ \lesssim \phi_1 \lesssim 17^\circ$). 
No member candidate is a significant outlier to the mean orbit (all within 2$\sigma$). 
Fitting all 46 members gives a consistent orbit (pericentre within 0.1\,kpc, apocentre within 1.5\,kpc). 

The members trace a track that is misaligned with the orbit by $\sim9^\circ$, while the individual stream stars' mean motion follows the orbit to within $\sim$1--2$^\circ$ (see Appendix \ref{app:pm}). 
To test whether this misalignment is set by our member selection, we searched the observed region of the stream for additional candidates that are consistent with the orbit within $2\sigma$ and $3\sigma$ and lie on the stream's CMD sequence. 
Adding the $2\sigma$ candidates leaves the misalignment unchanged, while adding the $3\sigma$ candidates removes it. 
Members may well be missing where the stream crosses heavily extincted regions, such as the Orion dust ring \citep{2015schlafly}, where metal-poor stream stars are very hard to recover in the CMD. 
The misalignment may therefore partly reflect where the stream can be observed and selected, but may not fully explain it.
Another possibility is that perturbations caused the stream track to deviate from its fitted orbit (see subsection \ref{subsec:satellite}). 

\textit{Vaigai} is on an eccentric, inclined halo orbit, with pericentre $9.17 \pm 0.04$\,kpc, apocentre $29.5 \pm 0.8$\,kpc, eccentricity $0.53 \pm 0.01$ and $z_{\rm max} = 28.0^{+0.7}_{-0.8}$\,kpc. 
It is currently passing through the Solar neighbourhood near pericentre, at $d \approx 1.5$\,kpc.
About the orbit, the stream has a width of $\sigma_w = 4.9^{+1.1}_{-0.8}$\,deg ($131^{+15}_{-13}$\,pc; $\sim$90\,pc about the stars' own track) and a line-of-sight depth of $119^{+15}_{-13}$\,pc. 
Its intrinsic radial-velocity dispersion is $\sigma_{v_r} = 3.9^{+0.9}_{-0.7}$\,km\,s$^{-1}$. 
The velocity dispersion and the stream's width are comparable to those of other star cluster streams, such as GD-1, Phoenix and AAU ($\sigma_v \approx 2$--4\,km\,s$^{-1}$), and well below those of dwarf galaxy streams, whose dispersions reach $\sim$8--20\,km\,s$^{-1}$ \citep[e.g.][]{2022li}. 
\textit{Vaigai} is therefore dynamically cold, consistent with a dark-matter-free, star-cluster-like progenitor.

\begin{figure*}
\centering
\includegraphics[width=\hsize]{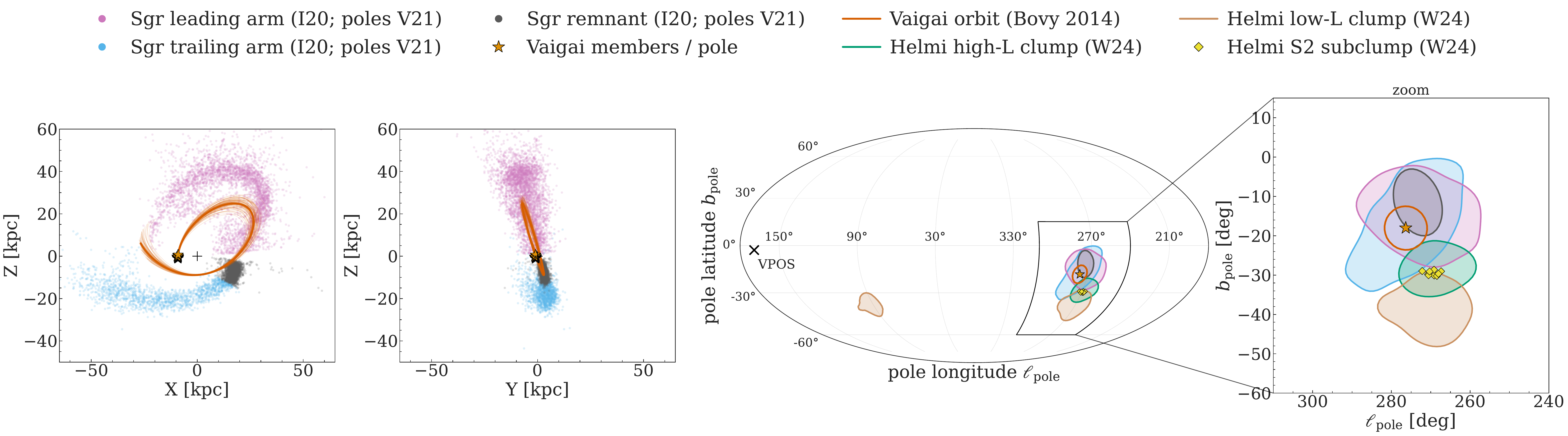}
\caption{Orbit of the \textit{Vaigai} stream compared with the disrupting Sagittarius (Sgr) dSph galaxy. \textit{Left, middle:} Galactocentric $X$--$Z$ and $Y$--$Z$ projections of Sgr RR Lyrae \citep{2020Ibata} (pink: leading, blue: trailing, grey: progenitor remnant), \textit{Vaigai} members (stars) and their median orbit in \texttt{MWPotential2014} \citep{2015bovy}; thin lines are intrinsic dispersion in the mean orbit. \textit{Right:} orbital poles (68\% contours) of Sgr \citep{2021Vasiliev}, \textit{Vaigai} and the nearby Helmi stream \citep{2024Woudenberg}, with a zoom on the boxed region. \textit{Vaigai}'s pole lies within the Sgr contours and is slightly offset from the Helmi stream, i.e., its orbit is in the same plane as Sgr.}
\label{fig:orbits-poles}
\end{figure*}

\begin{figure*}
\centering
\includegraphics[width=\hsize]{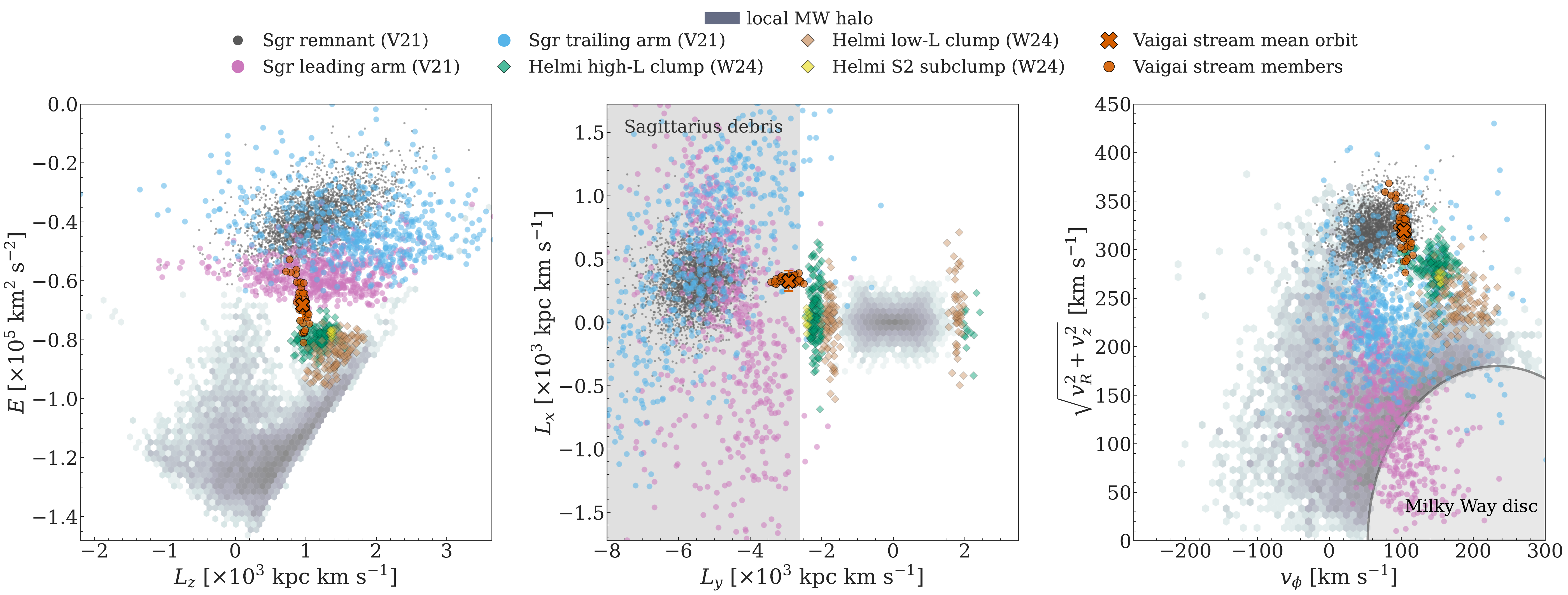}
\caption{Integrals of motion of the \textit{Vaigai} stream compared with the local (2.5kpc) MW halo, Sgr \citep{2021Vasiliev} and the Helmi stream \citep{2024Woudenberg}, computed in \texttt{MWPotential2014} \citep{2015bovy}. \textit{Left:} energy versus $L_z$. \textit{Middle:} $L_x$ versus $L_y$; the shaded band marks the Sgr debris selection that retains 99\% of the Sgr stream 6D members. \textit{Right:} Toomre diagram; the shaded region marks the Milky Way disc. \textit{Vaigai} members are shown as circles and their mean orbit as a cross. \textit{Vaigai} lies at the edge of the Sgr debris region in $L_x$--$L_y$ (Y--Z axis being the orbital plane of Sgr) and overlaps with the Sgr remnant in the Toomre diagram. While it is more bound than most observed Sgr debris, it is more consistent with a Sgr association than with the Helmi stream or the local MW halo, including the other halo substructures.}
\label{fig:E-L-toomre}
\end{figure*}

\subsubsection{Association to the Sagittarius dwarf galaxy stream}\label{subsec:sgr-association}

The Sgr dwarf spheroidal galaxy is the most massive satellite currently being disrupted by the Milky Way \citep{1994ibata}. 
Its tidal debris forms leading and trailing arms that wrap around the Galaxy on a nearly polar orbit, and they have been mapped in detail with RR Lyrae stars \citep{2020Ibata}, with 6D samples used to model the Sgr–Milky Way interaction \citep{2021Vasiliev}, and many other outer halo tracers. 
Because \textit{Vaigai}'s orbit inclination and eccentricity are very similar to those of the Sgr stream (Sect.~\ref{subsec:orbits}, Sgr: e$\sim$0.66, i$\sim$80$^\circ$), we compare it with Sgr. 
We also compare it with the Helmi stream \citep{1999Helmi}, a prominent accreted substructure near the Sun that is on a similar orbital plane to Sgr, which were accreted several Gyr ago \citep{2019Koppelman} and occupy a tight region of integral-of-motion space where debris from massive past accretion events that assembled the MW stellar halo remains clustered over long dynamical timescales.
\citet{2024Woudenberg} split the Helmi stream in $(L_z, L_\perp)$ into a high-$L_\perp$ clump (hiL, mostly stars resonantly trapped by the $\Omega_\phi{:}\Omega_z = 1{:}1$ resonance and phase-mixing slowly) and a low-$L_\perp$ clump (loL, mostly off-resonance), plus a small, kinematically cold subclump that lies on the resonance in the hiL clump.

Figure~\ref{fig:orbits-poles} compares \textit{Vaigai}'s orbit with the Sgr debris. In the Galactocentric $X$--$Z$ and $Y$--$Z$ projections (left and middle panels), the orbit roughly follows the Sgr stream's leading and trailing arms. 
The right panel shows that \textit{Vaigai}'s orbital pole lies within the 68\% contour of the Sgr debris poles, so it is moving in the Sgr orbital plane. 
The Helmi stream's pole is nearby but clearly offset. 
We also compared \textit{Vaigai}'s pole with those of the other known substructures of the local and inner stellar halo, and none lie close to it.

Figure~\ref{fig:E-L-toomre} shows the same comparison in integrals of motion, together with local halo stars within 2.5\,kpc. In energy and $L_z$ (left), \textit{Vaigai} overlaps partly with both Sgr and the Helmi stream.
\textit{Vaigai} is more tightly bound than most of the observed Sgr debris.
The angular-momentum components $L_x$ and $L_y$ (middle) trace the orientation of the orbital plane and therefore isolate Sgr debris very well. 
In this projection, \textit{Vaigai} falls at the edge of the region containing 99\% of the Sgr 6D members, away from the Helmi stream. 
The Toomre diagram (right) plots a star's azimuthal velocity, $v_\phi$, against its combined radial and vertical velocity ($v_R$,  $v_z$). 
\textit{Vaigai} overlaps with the Sgr stream remnant in the Toomre diagram. 

Taken together, the orbital plane, the E-$L$ distribution and the kinematics show that \textit{Vaigai} matches Sgr far better than the Helmi stream or any other known local halo substructure. 
We conclude that \textit{Vaigai} was most likely accreted onto the Milky Way as a satellite of the Sgr dwarf galaxy.

\subsection{Chemical abundances}\label{subsec:chem-abun}

\begin{figure}
\centering
\includegraphics[width=\linewidth]{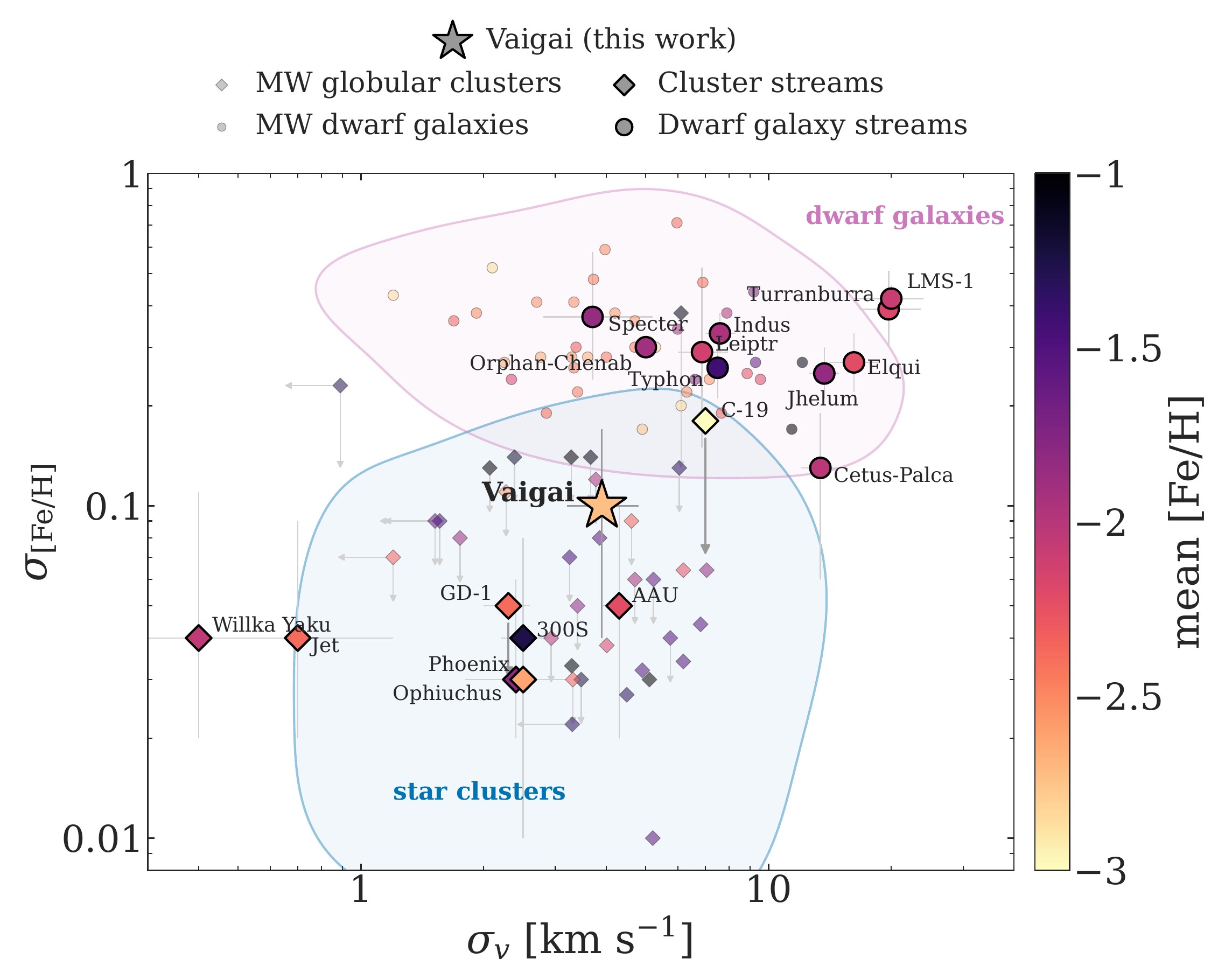}
\caption{Metallicity dispersion versus velocity dispersion for Milky Way globular clusters, dwarf galaxies \citep{2025pace}, eight cluster streams and 10 dwarf galaxy streams \citep{2022li,2025zhao,2026venn,2026Nogueira-Santos,2023koposov,2022chandra,2025atzberger,2021malhan}, coloured by mean [Fe/H]. Arrows denote upper limits. The contours separate the intact star clusters and dwarf galaxies. \textit{Vaigai} stream (star) lies in the star-cluster regime, indicating a cluster progenitor.}
\label{fig:gc-dg}
\end{figure}

Stellar abundances offer complementary diagnostics for understanding the progenitor of the \textit{Vaigai} stream and its association with the Sgr stream. 
At higher metallicity, Sgr stars show lower $[\alpha/\mathrm{Fe}]$ than Milky Way stars at comparable $[\mathrm{Fe/H}]$ \citep{deBoer2014MNRAS.443..658D,Hasselquist2017ApJ...845..162H}. 
Optical studies have also documented metallicity-dependent $s$-process abundance patterns in the Sgr remnant and its tidal debris \citep{Smecker-Hane2002astro.ph..5411S,Chou2010ApJ...708.1290C,McWilliam2013ApJ...778..149M}. 
At the much lower metallicities ($[\mathrm{Fe/H}] < -2$) sampled by \textit{Vaigai}, Sgr stars generally show halo-like $\alpha$-enhancement and a range of neutron-capture abundances across the remnant and tidal debris \citep{Hansen2018ApJ...855...83H, Sestito+2024A&A...689A.201S, Ou+2025AJ....169..279O}. 
These measurements allow us to compare the early enrichment histories of a classical dwarf spheroidal galaxy and its much smaller companion.

We note that one star, 9680, has a CEMP-$s/r$ \citep{Beers2005ARA&A..43..531B} or potentially CEMP-$i$ \citep{Hampel2016ApJ...831..171H} abundance pattern. Because these abundances are extrinsic and do not reflect \textit{Vaigai}'s primordial composition, we defer a detailed analysis of this star to a forthcoming paper and only briefly discuss them here and their implications in Section \ref{sec:AGB_mass_transfer}. 

Although we do not report them here, we see lithium abundances consistent with stars that have not undergone first dredge-up and sit on the Spite plateau \citep{Spite1982Natur.297..483S}, but we will delve into this more in our follow-up paper, as it is not pertinent to our characterisation of the \textit{Vaigai} stream and its association with Sgr.

To validate our abundance pipeline, we analyse the well-studied reference star BD+03 740 and compare it with the literature in Appendix~\ref{subsec:references_stars}.

\subsubsection{Metallicity dispersion}\label{subsec:met-disp}

The eleven \textit{Vaigai} stars have a mean [Fe/H] $= -2.70$ and a standard deviation of 0.16\,dex, comparable to their typical uncertainty of 0.15\,dex. 
A MCMC fit (Appendix~\ref{app:feh}, Figure~\ref{fig:feh_disp}) gives $\langle{\rm [Fe/H]}\rangle = -2.73^{+0.06}_{-0.05}$ and an intrinsic dispersion of $\sigma_{\rm [Fe/H]} = 0.10^{+0.07}_{-0.06}$\,dex, consistent with zero, so the observed spread is fully explained by the measurement uncertainties.

The six stars along high-extinction sightlines ($E(B-V) = 0.18$--0.57) have [Fe/H] on average $\sim$0.27\,dex higher than the five low-extinction stars ($E(B-V) < 0.06$; mean [Fe/H] $= -2.85$). 
We attribute this offset to systematics rather than to an intrinsic abundance spread. 
An overestimated $E(B-V)$ gives a photometric $T_{\rm eff}$ that is too hot, which raises the derived \ion{Fe}{i} abundance. 
The high-extinction stars also have the lowest-S/N spectra, where noise and continuum placement tend to inflate equivalent widths and favour detecting stronger lines, biasing \feh in the same direction. 
Within each subset the scatter (0.07--0.10\,dex) is smaller than the measurement uncertainties. 
The low-extinction stars, which also have our highest-S/N spectra, are also consistent with no intrinsic \feh dispersion.

Together with its small velocity dispersion ($\sigma_{\rm los} = 3.9^{+0.9}_{-0.7}$\,km\,s$^{-1}$), the absence of a measurable metallicity spread places \textit{Vaigai} in the star-cluster regime of Figure~\ref{fig:gc-dg}, much further away from dwarf galaxies and dwarf galaxy streams, which typically show $\sigma_{\rm [Fe/H]} \gtrsim 0.3$\,dex. 
These dispersions, rather than luminosity and size, which do not separate the two classes for streams (Appendix~\ref{app:mv-rh}, Figure~\ref{fig:mv-rh}), indicate that \textit{Vaigai}'s progenitor was a dark-matter-free star cluster.

\subsubsection{GC (anti)correlations}\label{subsec:light}

\begin{figure}
\centering
\includegraphics[width=\hsize]{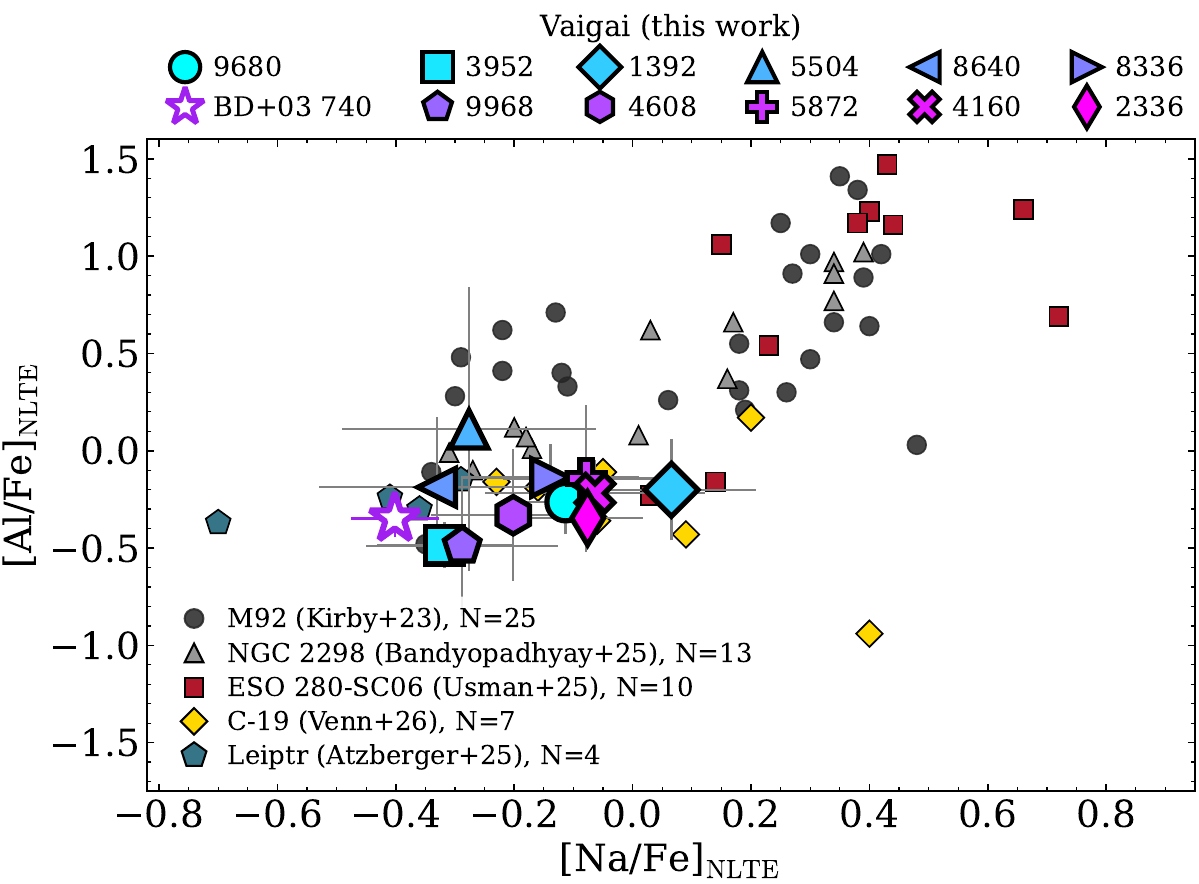}
\caption{NLTE [Al/Fe] versus [Na/Fe] for \textit{Vaigai} stream stars listed above the plot, compared with stars in M92, NGC 2298, ESO 280-SC06 and the C-19 stream for which published NLTE-corrected Na and Al abundances are available. \textit{Vaigai} stream stars' uncertainties are the line-to-line scatter. The GCs show a characteristic Na–Al correlation, whereas \textit{Vaigai} stream stars occupy the Na- and Al-poor region typical of MW Halo stars.}
\label{fig:light_elements}
\end{figure}

GCs show distinct light-element abundance patterns that arise when the products of hot hydrogen burning pollute the gas from which subsequent generations of cluster stars form. Processing through the Ne–Na and Mg–Al cycles can enhance Na and Al relative to the abundance trends of halo stars, whose natal gas was enriched primarily by supernovae. The Mg–Al cycle operates more efficiently at lower $\mathrm{[Fe/H]}$, producing a stronger metallicity dependence for Al enhancement than for Na. Consequently, more metal-poor clusters tend to exhibit larger star-to-star variations in Al \citep{2015Meszaros,2018pancino}. Under the definition adopted here, evidence of this high-temperature processing is required for classification as a GC.

Figure \ref{fig:light_elements} compares the NLTE [Na/Fe] and [Al/Fe] abundances of the \textit{Vaigai} stream with a subset of GCs and stellar streams. M92 ([Fe/H] $=-2.31$) shows the light-element variations typical of massive GCs, but has a star-to-star dispersion in $r-$process elements \citep{Kirby+2023ApJ...958...45K}. NGC 2298 is a low-mass, metal-poor Galactic globular cluster ($[\mathrm{Fe/H}]=-1.98$) that was likely accreted with Gaia-Enceladus \citep{Bandyopadhyay2025AJ....170...37B}, and ESO 280-SC06 is one of the least luminous and most metal-poor bound Galactic globular clusters ([Fe/H] $= -2.54$, $M \approx 10^{4.1}$ M$_\odot$) that may have experienced a large amount of mass loss based on its fraction of Al enhanced stars \citep{Usman+2025OJAp....8E..86U}. To complement these classical globular cluster abundance patterns, we include abundances from the most metal-poor stellar stream known ([Fe/H] $= -3.4$), C-19, that has properties resembling a star cluster \citep{2026venn}, and from the ultra-faint dwarf stream Leiptr \citep{2025atzberger}.

In each GC, the second-population stars extend along a Na–Al correlation to [Na/Fe] $\approx +0.7$ and [Al/Fe] $\approx +1.5$. However, the \textit{Vaigai} stars do not follow this sequence. All eleven have [Na/Fe] between $-0.46$ and $+0.07$ and [Al/Fe] between $-0.74$ and $+0.09$ (means of $-0.22$ and $-0.33$), and none departs from the group by more than its uncertainties. They lie on top of the first population stars of M92 and NGC 2298, as does the reference star BD+03 740. We therefore find no evidence for the light-element variations that define GCs under the definition adopted here.

\subsubsection{Carbon, nitrogen \& oxygen abundances}

Carbon abundances can help trace a stream’s early enrichment history. For example, \citet{Hansen2018ApJ...855...83H,Sestito+2024A&A...689A.201S,Ou+2025AJ....169..279O} report a lower incidence of carbon enhancement among metal-poor stars in the Sgr debris than in the MW halo.
However, for our \textit{Vaigai} stars, carbon is only weakly constrained. CH has a low dissociation energy (3.5,eV), so in warm, metal-poor dwarfs ($T_{\rm eff} \approx 5950--6560\ \rm{K}$) its abundance is so small that the CH G band (4220--4325,\AA) is not visible above the noise. The atomic \ion{C}{i} lines (4932, 5380 and $\sim$9100,\AA) are likewise absent and are strongly affected by NLTE. Only a strong carbon enhancement would be detectable in our spectra, so carbon cannot distinguish between a UFD and a star cluster origin. Neither the CN band nor the \ion{O}{i} triplet is detected, so we have no constraints on N or O. The exception is 9680 with strong CH and CN features, and an \ion{O}{i} triplet, which we present in a dedicated study.

\subsubsection{Neutron-capture elements}\label{subsubsec:ncap}

\begin{figure}
\centering
\includegraphics[width=\hsize]{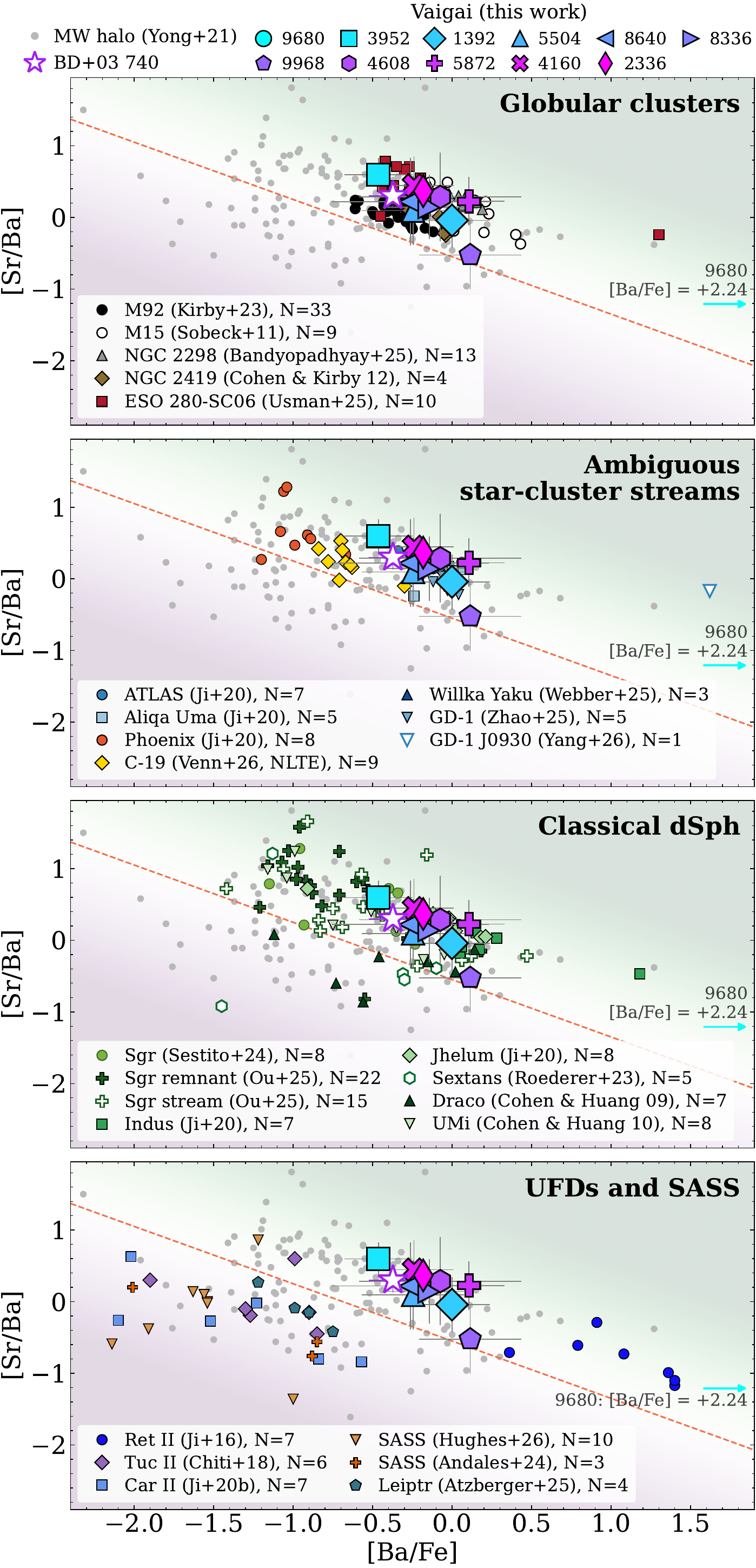}
\caption{[Sr/Ba] versus [Ba/Fe] for the \textit{Vaigai} stream (coloured symbols; repeated in every panel) compared with GCs, star-cluster streams of ambiguous origin, classical dSph, and UFDs and SASS stars (literature sources in Section~\ref{subsec:lit}). Grey points are MW halo stars \protect\citep{Yong2021MNRAS.507.4102Y}.
The dashed line is the halo/UFD dividing line of \protect\citet{Andales2024MNRAS.530.4712A}; the background shading only marks the side of the line. Arrows mark stars beyond the plotted range, labelled with their [Ba/Fe] where they are neutron-capture-rich stars. BD+03~740 is our reference star. Three stars with [Ba/Fe] < --2.4 lie outside the plotted range (one from Car II, and two SASS from \protect\citealt{Hughes2026ApJ..1009..187H}). \textit{Vaigai} abundances include NLTE corrections where available; literature values are as published, which are in NLTE for C-19 and GD-1 J0930+2902.}
\label{fig:ba_sr}
\end{figure}

The ratio of light to heavy neutron-capture elements, strontium to barium, is an important nucleosynthetic tracer of a system's star formation history. 
In the Galactic chemical evolution models of \citet{Kobayashi+2020ApJ...900..179K}, AGB stars provide most of the Galactic Ba. Strontium can be produced promptly by the weak $s-$process in massive stars and by neutron-capture events that preferentially populate the first peak, e.g., electron-capture supernovae and rare magneto-rotational supernovae. In systems that continue forming stars after metal-poor AGB stars return their ejecta, preferential enrichment in second-peak elements can raise [Ba/Fe] and lower [Sr/Ba]. Early $r-$process enrichment can also produce subsolar [Sr/Ba], as observed in Reticulum II \cite[][]{Ji+2016Natur.531..610J, Ji+2016ApJ...830...93J}.

To place the \textit{Vaigai} stream in the context of other halo systems, we compare its [Sr/Ba] and [Ba/Fe] with four groups of systems (Figure~\ref{fig:ba_sr}). Apart from 9680, Sr and Ba are the only neutron-capture elements that we could measure in our stars. 
Our literature samples are discussed in Section \ref{subsec:lit}, and we adopt the dividing line of \citet{Andales2024MNRAS.530.4712A}, digitised from their figure~3.
We shade the background according to this line, with purple representing the region populated by UFDs and SASS, and green populating GCs, ambiguous star clusters and classical dSphs. As the first populations of GCs retain the chemical information of their hosts, it is not surprising that they occupy the same chemical space.
Uncertainties on the \textit{Vaigai} stream ratios are line-to-line only; [Sr/Fe] and [Ba/Fe] are referenced to \ion{Fe}{ii}.

Figure~\ref{fig:ba_sr} places the \textit{Vaigai} stream firmly among systems that host a normal neutron-capture enrichment history.
All \textit{Vaigai} stars lie above the \citet{Andales2024MNRAS.530.4712A}
dividing line. In contrast, 83--100 per cent of
the stars in each UFD and SASS sample we consider fall below the line. 
The one UFD that occupies the halo sequence, Ret~II, does so because of a rare $r$-process
event that raised its [Ba/Fe] to $+0.4$--$+1.4$. Together with \textit{Vaigai}'s unresolved metallicity dispersion
($\sigma_{\rm [Fe/H]} < 0.23$~dex at 95 per cent confidence; subsection~\ref{subsec:met-disp}), this makes a UFD progenitor unlikely.

A classical dSph origin is similarly disfavoured. The association with Sgr suggests that \textit{Vaigai}'s progenitor was once a satellite of Sgr. Its upper limit on the intrinsic [Fe/H] spread is below the values typical of classical dSphs (\(\gtrsim 0.3\) dex), and its [Sr/Ba] ratios follow the halo sequence. We detect no Na or Al enhancements characteristic of multiple stellar populations in GCs (Figure~\ref{fig:light_elements}). The current samples of AAU, Willka~Yaku, and GD-1 likewise show no Na- or Al-enhanced stars \citep{2020ji, Webber2026ApJ...998..114W, 2025zhao}. The fraction of stars with these enhancements tends to decrease with cluster mass \citep[e.g.][]{Gratton+2019A&ARv..27....8G}, so a sample of ten stars could miss them even if \textit{Vaigai}'s progenitor hosted multiple stellar populations. We therefore classify \textit{Vaigai} as an ambiguous star-cluster stream, most likely the remnant of a low-mass cluster accreted with Sgr (Sect.~\ref{subsec:ass-streams}).

\subsubsection{Comparison with Sagittarius and the Milky Way halo}\label{subsubsec:fepeak}

\begin{figure*}
\centering
\includegraphics[width=\hsize]{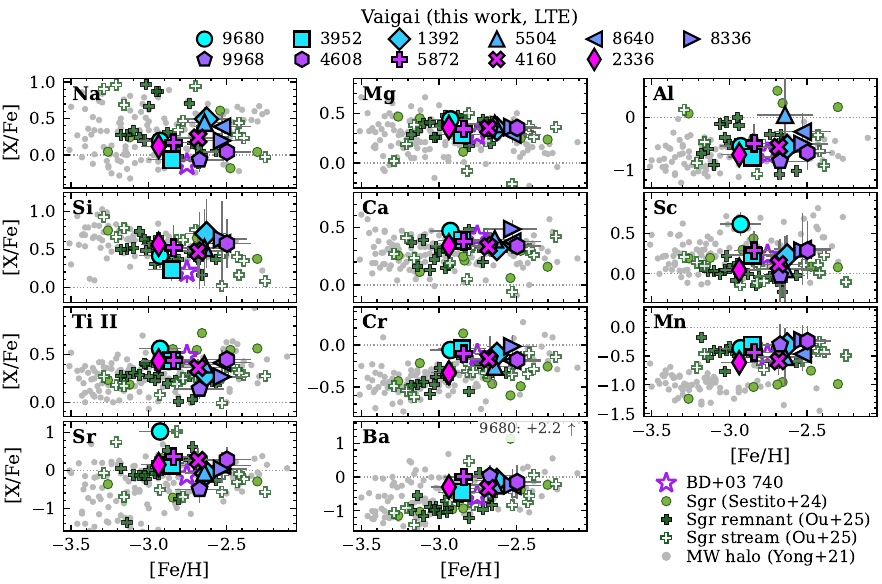}
\caption{
The LTE [X/Fe] abundance ratios against [Fe/H] for Na, Mg, Al, Si, Ca, Sc, Ti II, Cr, Mn, Sr and Ba. \textit{Vaigai} stream stars are shown with individual coloured symbols, as identified in the top legend. The reference star BD+03 740 is shown as an open purple star. Comparison samples are Sgr stars from \protect\citet[green circles]{Sestito+2024A&A...689A.201S}, the Sgr remnant (filled dark-green crosses) and stream (open dark-green crosses) samples of \protect\cite{Ou+2025AJ....169..279O}, and the MW halo sample of \protect\citet[grey points]{Yong2021MNRAS.507.4102Y}. Only very metal-poor ($\mathrm{[Fe/H]} \leq -2.0$) stars and detections are shown for the Sgr samples. All abundances are 1D LTE. The NLTE version of this figure is shown in Appendix \ref{app:nlte}. The dotted lines mark the solar ratio. The $\mathrm{[Ba/Fe]}$ of 9680 (+2.2) lies above the plotted range.}
\label{fig:grid_elements}
\end{figure*}

In Figure \ref{fig:grid_elements}, we compare our \textit{Vaigai} stream abundances with those of Sgr stars from \cite{Sestito+2024A&A...689A.201S} and \cite{Ou+2025AJ....169..279O}, and with metal-poor MW halo stars from \cite{Yong2021MNRAS.507.4102Y}. Because NLTE corrections are not readily available for these literature studies, we present our LTE abundances here and include our NLTE-corrected abundances in Appendix \ref{app:nlte}. \textit{Vaigai} closely resembles the Sgr core and stream samples of \cite{Ou+2025AJ....169..279O}, whose abundance analysis shares many similarities with our approach (SMHR with MOOG and linemake line data).

The Al and Mn abundances in both our sample and \cite{Ou+2025AJ....169..279O} differ from those in \cite{Sestito+2024A&A...689A.201S}. Both our study and \cite{Ou+2025AJ....169..279O} used spectrum synthesis to account for the broad neighbouring features around the \ion{Al}{i} resonance lines at 3944 and 3961\AA{} and the hyperfine structure of the 
\ion{Mn}{i}. \cite{Sestito+2024A&A...689A.201S} used equivalent widths. Our Mn abundances are also higher than those of \cite{Yong2021MNRAS.507.4102Y}, whose equivalent-width analysis included hyperfine structure.

\textit{Vaigai}'s abundance pattern matches that of very metal-poor Sgr stars, consistent with the dynamical evidence for a former association. A star cluster's abundances reflect the composition of the gas from which it formed \citep[e.g.][]{2024monty}, so this agreement is expected if \textit{Vaigai}'s progenitor formed in Sgr. At low metallicities, however, Sgr and MW halo stars span similar abundance ranges \citep{Smecker-Hane1998AAS...192.6613S}. The chemistry therefore supports a Sgr origin when considered alongside the dynamical evidence.

\section{Discussion}\label{sec:discussion}

Table~\ref{tab:properties} summarises the properties of \textit{Vaigai} stream derived in Sect.~\ref{sec:results}. Here we use them to further discuss and answer two questions: where \textit{Vaigai} came from (Sect.~\ref{subsec:satellite}), and what kind of system its progenitor was (Sects.~\ref{subsec:gcufd} and \ref{subsec:ass-streams}). 


\begin{table}
\centering
\renewcommand{\arraystretch}{1.3}   
\caption{Properties of the \textit{Vaigai} stellar stream.}
\label{tab:properties}
\begin{tabular}{ll}
\hline
\textbf{Property} & \textbf{Value}\\
\hline
\multicolumn{2}{c}{\textbf{Structure}} \\
Members (with RVs) & 46 (16)\\
Observed length & $1.92 \pm 0.05$\,kpc\\
Heliocentric distance & $1.44 \pm 0.04$\,kpc \\
Width, $\sigma_{\phi_2}$ (about the orbit) & $4.9^{+1.1}_{-0.8}$\,deg \\
Width (about the track) & $90^{+8}_{-10}$\,pc \\
Depth, $\sigma_d$ & $119^{+15}_{-13}$\,pc \\
\hline
\multicolumn{2}{c}{\textbf{Velocity dispersions}} \\
$\sigma_{\rm los}$ & $3.9^{+0.9}_{-0.7}$\,km\,s$^{-1}$ \\
$\sigma_{v_{\rm GSR}}$ & $4.2^{+1.0}_{-0.8}$\,km\,s$^{-1}$ \\
$\sigma_{v_{\phi_1}}$ & $5.6^{+3.2}_{-2.9}$\,km\,s$^{-1}$ \\
$\sigma_{v_{\phi_2}}$ & $7.8^{+2.1}_{-1.7}$\,km\,s$^{-1}$\\
\hline
\multicolumn{2}{c}{\textbf{Orbit}} \\
Pericentre, $r_{\rm peri}$ & $9.17 \pm 0.04$\,kpc \\
Apocentre, $r_{\rm apo}$ & $29.5 \pm 0.8$\,kpc \\
$z_{\max}$ & $28.0^{+0.7}_{-0.8}$\,kpc \\
Eccentricity, $e$ & $0.53 \pm 0.01$ \\
Galactocentric radius & $9.23^{+0.04}_{-0.03}$\,kpc\\
Galactocentric velocity, $v_r$ & $+30.6^{+2.2}_{-2.0}$\,km\,s$^{-1}$\\
Orbital phase & $0.010 \pm 0.001$ \\
Inclination, $i$ & $72.0 \pm 0.4$\,deg\\
Circularity, $L_z/L_{\rm c}(E)$ & $0.227^{+0.006}_{-0.007}$ \\
\hline
\multicolumn{2}{c}{\textbf{Progenitor}} \\
Age (CMD) & $12.9 \pm 1.1$\,Gyr\\
Stellar mass (CMD) & $M_\star > 126^{+22}_{-20}$\,M$_\odot$  \\
Dynamical mass (width) & $\sim1.8\times10^{5}$\,M$_\odot$ \\
Mean metallicity & $-2.73^{+0.06}_{-0.05}$ \\ 
Metallicity dispersion & $0.10^{+0.07}_{-0.06}$ \\
\hline
\end{tabular}
\end{table}

\subsection{The disrupted satellite-of-a-satellite of the Galaxy}\label{subsec:satellite}

\begin{figure}
\centering
\includegraphics[width=\hsize]{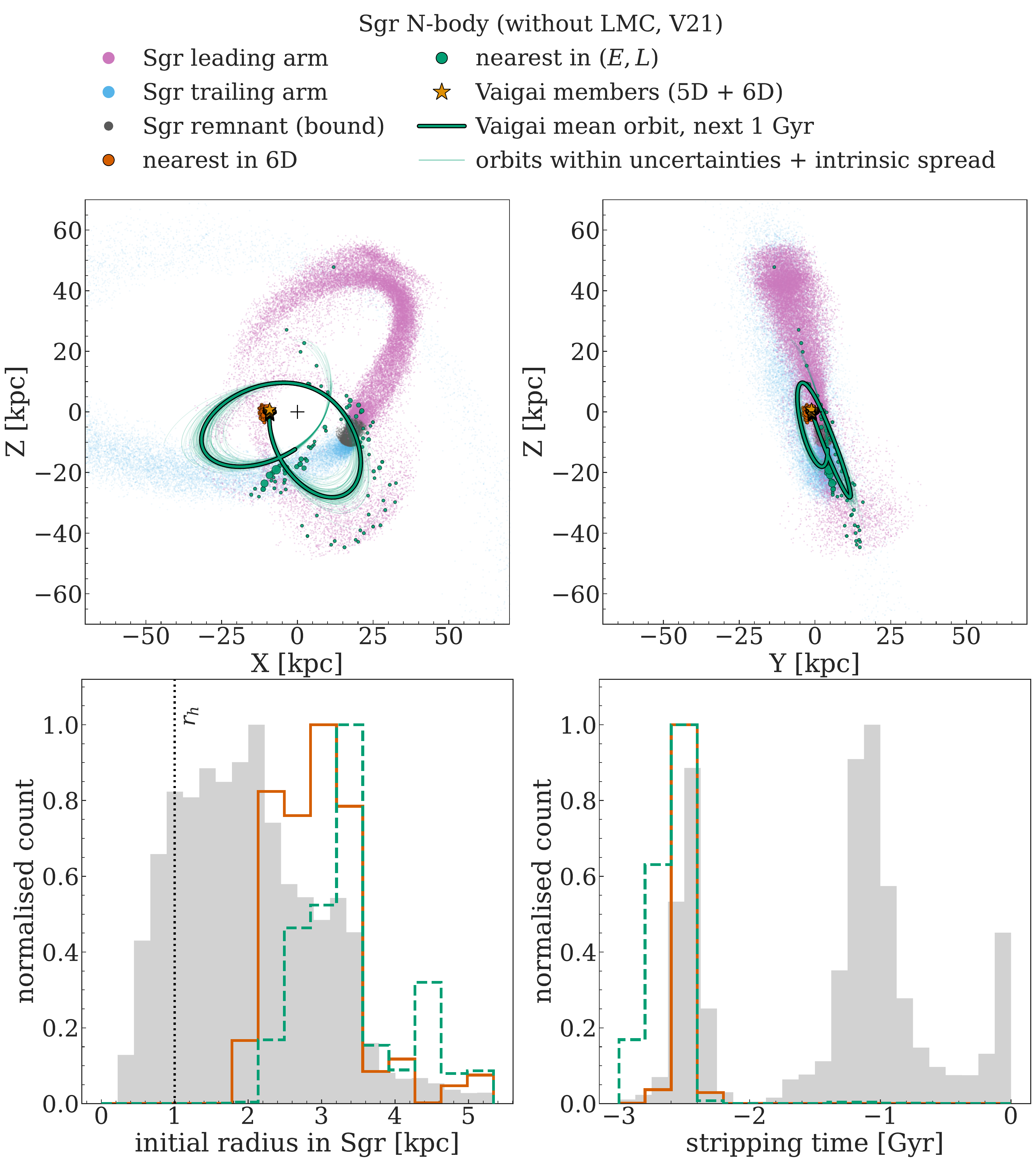}
\caption{\textit{Vaigai} in the Sgr N-body model (stars+dark matter) of \citet{2021Vasiliev} without including the LMC's infall in the underlying Galactic potential. \textit{Top:} Galactocentric $X$--$Z$ and $Y$--$Z$ projections of the Sgr leading (pink) and trailing (blue) arms and remnant (grey), with \textit{Vaigai} members (stars), their mean orbit over the next 1\,Gyr (thick line) and orbits sampled within uncertainties and intrinsic spread (thin lines). Particles nearest to \textit{Vaigai} in 6D (orange) and in $(E,\mathbf{L})$ (green) are highlighted. \textit{Bottom:} initial radius in Sgr and stripping time of these particles compared with all Sgr debris (grey); the dotted line marks the Sgr half-light radius. \textit{Vaigai}-like particles were stripped $\sim$2.5\,Gyr ago from the outskirts of Sgr.}
\label{fig:nbody_nolmc}
\end{figure}

To test whether \textit{Vaigai} was brought in by Sgr, we compare it with the Sgr N-body simulations of \citet{2021Vasiliev}, which were fitted to match the observed properties of the Sgr stream. 
We select the Sgr particles closest to \textit{Vaigai} in 6D (scaled by its intrinsic spread and orbit uncertainty) and in $(E, \mathbf{L})$ (by their Mahalanobis distance to \textit{Vaigai}). 
In the model without the LMC (Figure~\ref{fig:nbody_nolmc}), the closest particle in $(E,\mathbf{L})$ lies within $0.6\sigma$ of \textit{Vaigai}. 
In 6D, the model is too sparse near the Sun to sample \textit{Vaigai}'s thin, cold track (the nearest particles lie $\sim$3\,kpc and $\sim$60\,km\,s$^{-1}$ away), but both selections pick out the same population: leading-arm debris stripped $\sim$2.5\,Gyr ago from the outskirts of Sgr, at initial radii of $\sim$3\,kpc, three times its stellar half-light radius. 
The trailing arm never reaches \textit{Vaigai}'s orbital energy. 
Independently of any selection, \textit{Vaigai}'s orbit traces the oldest wrap of the Sgr leading arm over the next 1\,Gyr: 98 per cent of its orbits sampled within the uncertainties pass through Sgr debris stripped $2.56^{+0.06}_{-0.07}$\,Gyr ago.
The model with the LMC gives the same picture with a weaker match in particles ($4.1\sigma$ in $(E,\mathbf{L})$), because its first pericentre is later and further out (Appendix~\ref{app:nbody}).

Leaving Sgr this early requires an old progenitor in its outskirts, consistent with \textit{Vaigai}'s age of \(12.9\pm1.1\),Gyr.
Its metallicity points the same way: stars as metal-poor as \textit{Vaigai} make up only $\sim$0.1 per cent of the Sgr stream (Appendix~\ref{app:sgr-mdf}), consistent with an origin in Sgr's metal-poor outskirts, which were the first to be stripped.

None of the known Sgr GCs can be that progenitor: even the most metal-poor ones ([Fe/H] \(\approx-2.3\); e.g. Terzan 8) are more metal-rich than \textit{Vaigai} (\(-2.73\)), suggesting that the original cluster was fully disrupted. The \(\sim9^\circ\) misalignment between \textit{Vaigai}'s track and its orbit (Appendix~\ref{app:pm}) may also reflect tidal preprocessing within Sgr before the stream was stripped \citep[e.g.][]{2021malhanb}, or perturbations from repeated encounters with Sgr debris, since the two still share nearly the same orbit.
\textit{Vaigai} is therefore most likely a small stellar system stripped from the outer parts of Sgr during its earliest pericentric passage onto the MW: a disrupted satellite of a satellite of the Galaxy. 
The faintest ambiguous satellites are often too distant for full chemodynamical study to confirm the nature of their progenitor, because even their brightest stars are beyond the reach of current high-resolution spectrographs \citep[e.g.][]{2026cerny}. 
Nearby streams such as \textit{Vaigai}, whose members are bright enough for high-resolution spectroscopy, offer a complementary route to the nature of these ambiguous low-mass systems.


\subsection{A small star cluster of extragalactic origin}\label{subsec:gcufd}

\begin{figure}
\centering
\includegraphics[width=\hsize]{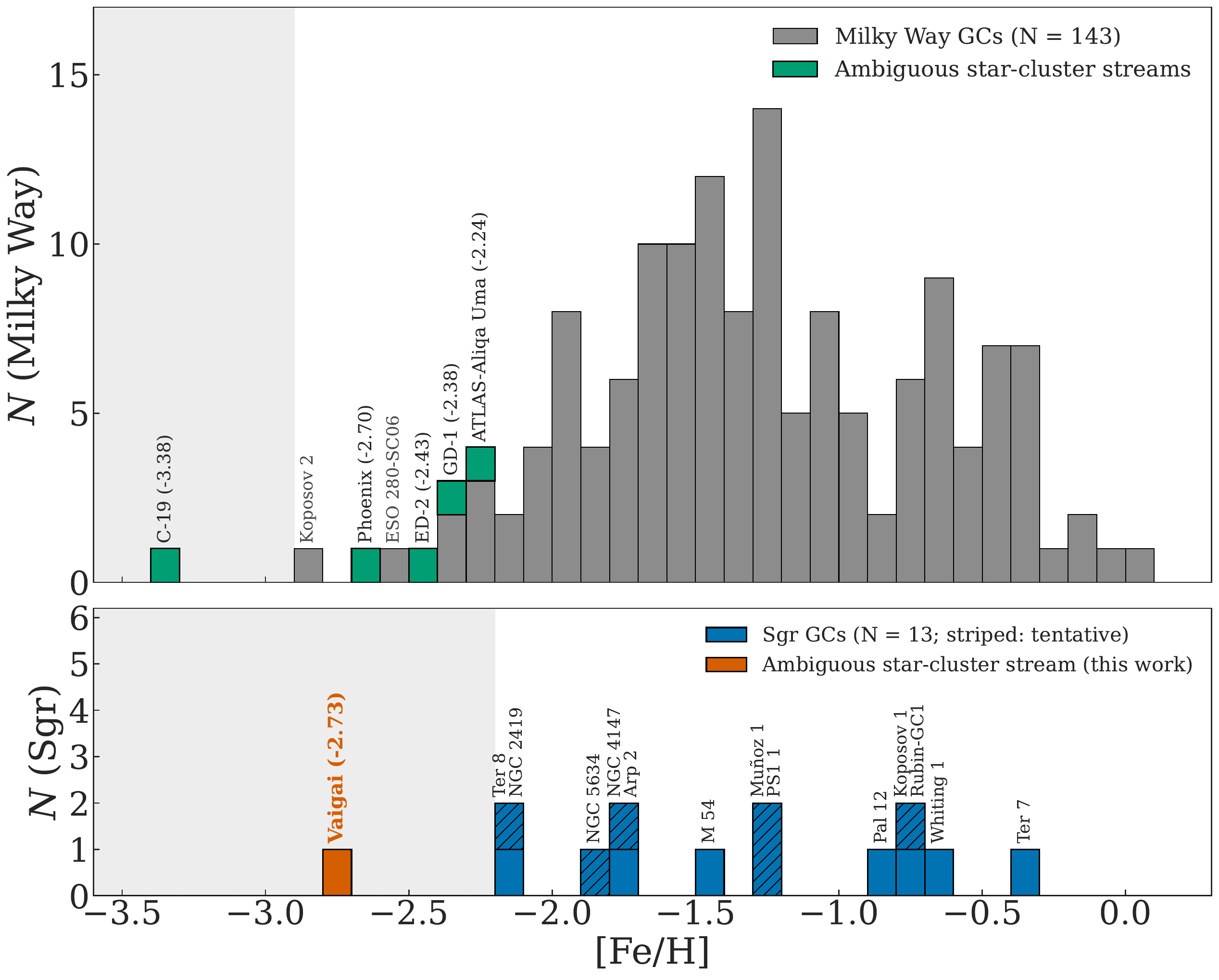}
\caption{Metallicity distributions of GCs in the MW (top; \citealt{2010harris,2026usman,2026bellazzini}) and Sgr (bottom; \citealt{Bellazzini2020,2026cerny,2026ceccarelli,2026pai}; hatched: tentative members). Ambiguous star-cluster streams are shown in green (MW; \citealt{2020ji,2024balbinot,2025zhao,2026venn}) and orange (\textit{Vaigai}, this work). Shaded regions lie below the most metal-poor intact star cluster of each population. \textit{Vaigai} is the most metal-poor (ambiguous) star cluster (by $\sim$0.5\,dex) of the Sgr dwarf galaxy as it is being accreted onto the MW.}
\label{fig:mdf-mw-sgr}
\end{figure}

At \(\mathrm{[Fe/H]} = -2.73\), \textit{Vaigai} extends the Sgr cluster population to lower metallicities (Figure~\ref{fig:mdf-mw-sgr}). 
Its age (\(12.9\pm1.1\)\,Gyr) places it at the old, metal-poor end of the extrapolated Sgr age--metallicity relation (Appendix~\ref{app:amr}, Figure~\ref{fig:amr}). 
This metallicity offset is similar to that between accreted cluster streams and intact accreted clusters (Appendix~\ref{gc-vs-streams}, Figure~\ref{fig:accreted-gc-mdf}), suggesting that the most metal-poor clusters are disrupted first and thus missing from the surviving MW/Sgr population.
Its width ($\sim$90\,pc) implies a progenitor mass of $\sim$3$\times10^{5}$\,M$_\odot$ \citep[following][]{2018shipp}, typical of low-mass globular clusters, although this assumes a circular orbit and is only an order-of-magnitude estimate.

Tidal features reported around several Sgr clusters \citep[Arp 2, Ter 7, Ter 8, Whiting 1, and Pal 12;][]{2026chen,2026wang} were identified photometrically and astrometrically and may be contaminated by Sgr debris with similar positions, proper motions, and CMDs \citep{2026chen}. 
In other cases, associations between cluster streams and their host galaxies rely on integrals of motion, where debris from different mergers can overlap \citep[e.g.][]{2021bonaca,2022malhan}. 
The combined chemical and dynamical evidence links \textit{Vaigai} to a dwarf galaxy that is still disrupting (Sects.~\ref{subsec:sgr-association} and \ref{subsec:satellite}). To our knowledge, it is the first spectroscopically confirmed stream attributed to a disrupted Sgr star cluster.

\subsection{Ambiguous star cluster streams}\label{subsec:ass-streams}

Using the EDGE simulations, \cite{Taylor2025Natur.645..327T} showed that a single, self-quenching burst of star formation in a low-mass dark matter halo can produce systems with bulk properties intermediate between those of GCs and dwarf galaxies. 
They termed these systems globular-cluster-like dwarfs (GCDs) and proposed C-19 and Reticulum II as candidates. 
Their comparison of sizes, luminosities, dynamical masses, and age and metallicity spreads does not address the light-element abundance patterns characteristic of multiple stellar populations in GCs (Figure~\ref{fig:light_elements}). 
This distinction matters for our classification, and we retain C-19 as an ambiguous star-cluster stream. We also retain Reticulum II among the UFDs in Figure~\ref{fig:ba_sr}, where its strong $r-$process enrichment accounts for the higher $[\mathrm{Ba/Fe}]$ and lower $[\mathrm{Sr/Ba}]$ of its $r-$process-enhanced stars relative to most other UFD stars shown.

Under our classification scheme, GC identification requires light-element abundance variations characteristic of multiple stellar populations and an unresolved \feh spread. \cite{2020ji} classified AAU and Phoenix as disrupted GCs based on their narrow morphologies, small velocity dispersions, and unresolved iron spreads, but their tentative Na–Mg anticorrelation was consistent with measurement noise. We therefore classify both as ambiguous star-cluster streams. \textit{Vaigai} presents a similar case: its light-element measurements do not establish the required correlations, although a GC progenitor remains viable. The 300S stream meets both criteria: \cite{Usman2024MNRAS.529.2413U} found no detectable iron dispersion and identified an N- and Na-enhanced, O-depleted member characteristic of multiple stellar populations.

As pointed out by \cite{Gratton+2019A&ARv..27....8G}, the fraction of stars with light-element signatures of hot hydrogen burning increases with initial cluster mass. Future simulations could test whether some metal-poor streams come from clusters that fell below the mass or density needed to form multiple stellar populations. These conditions depend on the enrichment mechanism, such as accretion of asymptotic giant branch ejecta from the host galaxy \citep{Bekki2026MNRAS.tmp.1743B} or the formation of a supermassive star within the cluster \citep{Gieles2025MNRAS.544..483G}. This would help determine whether ambiguous star-cluster streams trace the low-mass end of GC formation or a distinct formation pathway.

\subsection{The presence of an AGB mass transfer product} \label{sec:AGB_mass_transfer}

The serendipitous discovery of the CEMP-$s/r$ star 9680 in the \textit{Vaigai} stream aligns with the recent discussion from \cite{Weatherford+2026arXiv261030264W}. 
Their simulations show that binaries capable of AGB mass transfer are more likely to survive in diffuse clusters, where encounters that can harden or disrupt them are less frequent. If 9680 acquired its carbon and neutron-capture enhancement from an AGB companion, its presence suggests a low-density progenitor for \textit{Vaigai}. The possible detection of an AGB mass-transfer product is particularly striking given how few evolved members we expect in the observed stretch of \textit{Vaigai} (Sect.~\ref{subsec:cmd}). If this interpretation is correct, at least one member of the original cluster evolved through the red giant branch and reached the AGB.


\section{Conclusions}\label{sec:conclusions}

In this work, we have spectroscopically confirmed and characterised \textit{Vaigai}, the candidate Stream \#17 identified by \texttt{STREAMFINDER} algorithm in \textit{Gaia} DR3, through full chemodynamical analysis. 
Our main results are:

\begin{itemize}
    \item \textbf{The nearest, faintest stellar stream.} At $1.44\pm0.04$\,kpc, \textit{Vaigai} is the closest known coherent stellar stream. With $M_V\approx+0.1$ and $M_\star\gtrsim126$\,M$_\odot$ in its detected section, it is also the faintest. All 46 members are main-sequence or turnoff stars.
    \item \textbf{An old, very metal-poor, chemically homogeneous population.} The stream has $\langle{\rm [Fe/H]}\rangle=-2.73^{+0.06}_{-0.05}$ and no resolved metallicity spread ($\sigma_{\rm [Fe/H]}=0.10^{+0.07}_{-0.06}$\,dex; $<0.23$\,dex at 95\% confidence). Its CMD age is $12.9\pm1.1$\,Gyr.
    \item \textbf{A star cluster progenitor.} \textit{Vaigai} is dynamically cold ($\sigma_{\rm los}=3.9^{+0.9}_{-0.7}$\,km\,s$^{-1}$) and narrow ($\sim$90--130\,pc), and it lies in the star-cluster regime of the metallicity versus velocity dispersion plane. Its [Sr/Ba] follows the halo sequence, unlike ultra-faint dwarfs. Without detected Na--Al enhancements, we classify it as an ambiguous star-cluster stream from a low-mass, dark-matter-free star cluster.
    \item \textbf{A former satellite of Sagittarius.} \textit{Vaigai}'s orbital pole lies within the Sgr debris, and its energy and angular momentum match Sgr. Its abundances match those of very metal-poor Sgr stars. In N-body models of Sgr, \textit{Vaigai}-like debris was stripped $\gtrsim$2.5\,Gyr ago, during Sgr's earliest modelled pericentre, from $\sim$3\,kpc, three times Sgr's half-light radius.
    \item \textbf{The most metal-poor cluster of Sgr.} \textit{Vaigai} is $\sim$0.5\,dex more metal-poor than any surviving Sgr globular cluster. 
\end{itemize}

\section*{Data Availability}
Line-by-line abundances and 1D spectra for all of our 12 \textit{Vaigai} stream stars and the 2 reference stars will be made publicly available on CDS/Zenodo after acceptance. 

\begin{acknowledgements}

AV thanks Rodrigo Ibata for his guidance and for many insightful suggestions that shaped the analysis presented in this work. 
AV thanks Else Starkenburg for her mentorship and constant encouragement.
AV thanks Hanneke Woudenberg, Piercarlo Bonifacio, Elisabetta Caffau, Chervin Laporte, Guillaume Thomas, Giuseppina Battaglia, Nora Shipp, Julio Navarro, and Simon Smith for helpful discussions on this work. 

AV and MM thank Kim Venn, and \href{https://nfc.uvic.ca/}{\textcolor{black}{the UVic NFC group}} for helpful discussions on this work. 
AV acknowledges support from an early-career visitor fellowship at the Instituto de Astrof\'isica de Canarias (IAC), Tenerife, during which this paper was written.
AV thanks Ewoud Wempe for moral support.
AV acknowledges support from the Dutch Research Council (NWO) through a Rubicon grant, the Canadian Institute for Theoretical Astrophysics (CITA) through a CITA National Fellowship and the International Astronomical Union (IAU) and the Gruber Foundation (TGF) through a IAU TGF Fellowship.

MM thanks Andrew McWilliam and Ana Bonaca at the Carnegie Observatories for their advice and encouragement. MM also thanks Julie Xue for their assistance during the November observing run. Support for this work was provided by NASA through the NASA Hubble Fellowship grant \#HST-HF2-51560 awarded by the Space Telescope Science Institute, which is operated by the Association of Universities for Research in Astronomy, Inc., for NASA, under contract NAS5-26555.

This paper includes data gathered with the 6.5-metre Magellan Telescopes located at Las Campanas Observatory, Chile.
We are grateful to the Las Campanas Observatory staff for their support, which made these observations possible. We would like to specifically thank (in no particular order) Carlos Contreras, Gonzalo Díaz, Jorge Bravo, Carla Fuentes, Fernanda Milla, Angélica Suárez, Roger Leiton, and Tomas Emilio Cerda who were involved in these observations.

This work has made use of data from the European Space Agency (ESA) mission Gaia (https://www.cosmos.esa.int/gaia), processed by the Gaia Data Processing and Analysis Consortium (DPAC, https://www.cosmos.esa.int/web/gaia/dpac/consortium). Funding for the DPAC has been provided by national institutions, in particular the institutions participating in the Gaia Multilateral Agreement.

\end{acknowledgements}

\bibliographystyle{aa}
\bibliography{refs}

\begin{appendix}
\nolinenumbers

\section{Atomic data and line list}\label{app:linelist}

The initial line list was drawn from the turn-off star analyses of \citet{Caffau2013} and \citet{Bonifacio2015}, supplemented with lines from the S5 line list \citep{2020ji} and \citet{Roederer2018}. We inspected every line by eye in the MIKE spectra using REvIEW.

The final equivalent-width (EW) list contains 94 lines: 57 Fe\,\textsc{i}, 9 Fe\,\textsc{ii}, 11 Ti\,\textsc{ii}, 9 Ca\,\textsc{i}, 4 Mg\,\textsc{i}, 3 Cr\,\textsc{i} and 1 Ni\,\textsc{i}. These span reduced equivalent widths of roughly $-6.3 < \log(\mathrm{EW}/\lambda) < -4.3$ and excitation potentials of 0--3.9\,eV. Weak lines detected in only some stars were retained to maximise the number of Fe\,\textsc{ii} lines available for the ionisation balance; for these lines we quote upper limits where appropriate.

Transition probabilities were taken preferentially from laboratory measurements compiled in linemake \citep{Placco2021}:
\begin{itemize}
\item Fe\,\textsc{i}: \citet{OBrian1991}, \citet{DenHartog2014}, \citet{Ruffoni2014} and \citet{Belmonte2017}
\item Fe\,\textsc{ii}: \citet{DenHartog2019} and \citet{Melendez2009}
\item Ti\,\textsc{ii}: \citet{Wood2013}
\item Ca\,\textsc{i}: \citet{DenHartog2021}
\item Mg\,\textsc{i}: \citet{PehlivanRhodin2017}
\item Cr\,\textsc{i}: \citet{Sobeck2007}
\item Ni\,\textsc{i}: \citet{Wood2014}
\end{itemize}

Every $\log gf$ was cross-checked against the NIST Atomic Spectra Database \citep{Kramida2024}. Where the linemake value is quoted to lower precision than a NIST value of accuracy grade A or B+, or where no laboratory value is available in linemake, we adopted the NIST value and cite its original source. These are mainly the Oxford absorption measurements of \citet{Blackwell1979a,Blackwell1979b,Blackwell1980,Blackwell1982} and \citet{OBrian1991}. Lines whose only available $\log gf$ has a NIST grade of D or worse were excluded. For Fe\,\textsc{ii} we retain the laboratory and semi-empirical values; the NIST values (grades C--D+) are 0.1--0.3\,dex higher for several lines. The Mg\,\textsc{i} 4702.99\,\AA\ value is theoretical \citep{Chang1990}. Van der Waals broadening constants are from \citet{Barklem2000} and, for Fe\,\textsc{ii}, \citet{Barklem2005}, where available; the Uns\"old approximation is used otherwise. 
Wavelengths, excitation potentials, $\log gf$ values and their sources for all lines will be available on CDS/Zenodo after acceptance of this paper.

Strong, blended or hyperfine-split features were analysed by spectrum synthesis rather than EWs. These are:
\begin{itemize}
\item Na D
\item the Mg b triplet and the Mg\,\textsc{i} 3829--3838\,\AA\ fine-structure blends
\item Ca\,\textsc{i} 4226\,\AA
\item Sr\,\textsc{ii} 4077 and 4215\,\AA
\item Ba\,\textsc{ii} 4554, 4934, 5853, 6141 and 6496\,\AA
\item Al\,\textsc{i} 3944 and 3961\,\AA
\item Mn\,\textsc{i} 4030--4034\,\AA
\item Sc\,\textsc{ii} 4246\,\AA
\end{itemize}

Synthesis line lists were built from linemake, combining the laboratory data above with Kurucz data for blending transitions. Our own merge keeps all fine-structure components of each transition. Hyperfine and isotopic structure is included for Ba\,\textsc{ii}, Mn\,\textsc{i}, Sc\,\textsc{ii} \citep{Lawler2019} and Al\,\textsc{i} \citep[VALD;][]{Ryabchikova2015}. Molecular lines (CH, CN, C$_2$, MgH) were taken from the fork of linemake that uses the corrected \citet{Masseron2014} CH list.

\section{Orbit--track misalignment}\label{app:pm}

\begin{figure}
\centering
\includegraphics[width=\hsize]{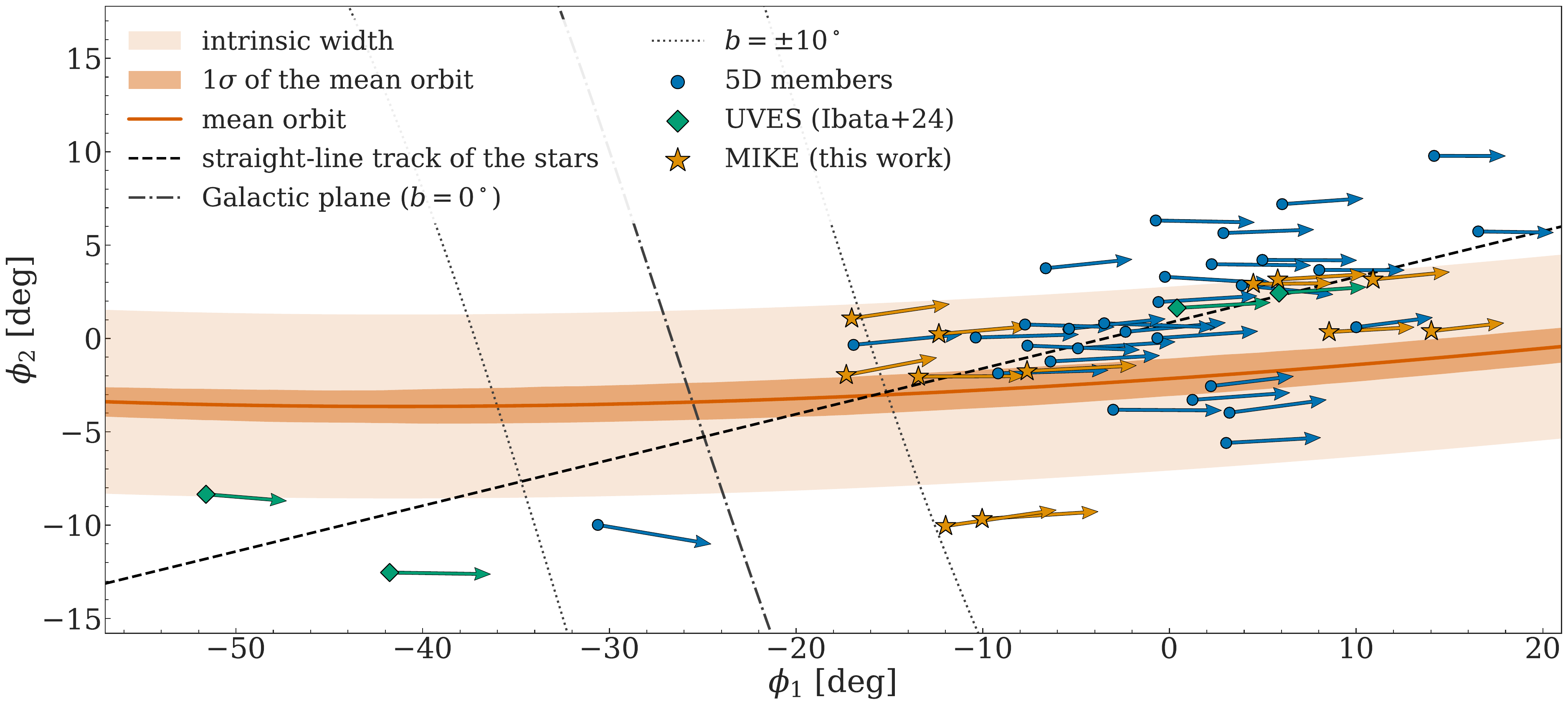}
\caption{\textit{Vaigai} members in the stream frame with the mean orbit (solid line), its $1\sigma$ uncertainty (dark band) and the intrinsic width (light band). Arrows show each star's proper motion corrected for the solar reflex motion, as its displacement over 0.4\,Myr. The dashed line is a straight-line fit to the stars' positions.}
\label{fig:pm_quiver}
\end{figure}

Although the members' positions trace a track inclined by $\sim$9$^\circ$ to the mean orbit (Figure~\ref{fig:pm_quiver}), their reflex-corrected proper motions follow the orbit: the mean offset between each star's direction of motion and that of the orbit at the same $\phi_1$ is $-1.0\pm0.4^\circ$, and 41 of the 46 stars agree with the orbit's direction within $2\sigma$. The stars therefore move along the mean orbit, not along the track that their positions trace.

\section{Reference star abundance analysis}\label{subsec:references_stars}

Both BD+03 740 and HD74000 were observed during very bad weather on 2026-11-16. Despite their bright magnitudes and longer exposure times than those of our \textit{Vaigai} stars, they achieve only modest S/N values (see Table \ref{tab:obs}). We took great care to filter individual exposures, vetting for oversaturated frames when clouds were not present and undersaturated frames during thick cloud cover. Both stars were integral to our analysis, so we thank the Las Campanas Observatory staff for operating the telescope under such unfavourable conditions.

\begin{figure}
\centering
\includegraphics[width=\hsize]{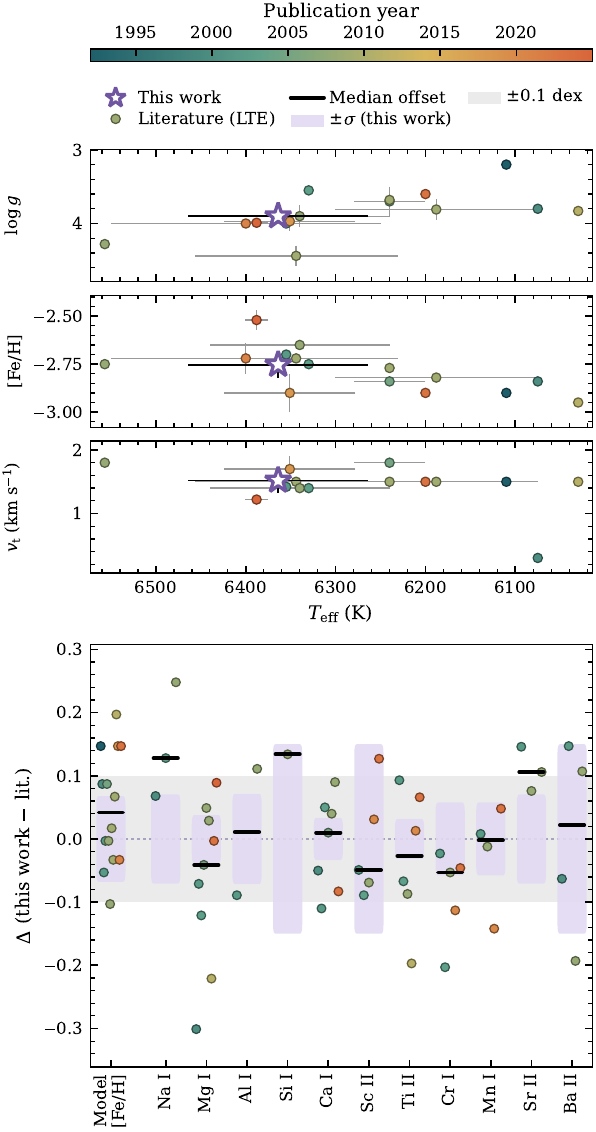}
\caption{Comparison of our analysis of the reference star BD+03\,740 with literature studies (Table~\ref{tab:ref_lit}). The top three panels show \logg, \feh and \vt\ against \teff\ adopted by each study as circles, coloured by publication year. The value adopted in this work is given by the open purple star. The bottom panel gives the abundance differences, $\Delta = $ this work $-$ literature, for the model-atmosphere \feh and the [X/Fe] ratios reported in this paper. Black bars mark the median difference for each species, lavender boxes our $\pm1\sigma$ uncertainty, and the grey band $\pm0.1$\,dex. Only LTE literature values are shown.}
\label{fig:ref_stellar_params}
\end{figure}

Here, we only compare with BD+03 740 because it has the closest metallicity to our stream stars. 
To validate our analysis, we compile a list of literature studies which determine parameters for our reference stars which we summarise in Table \ref{tab:ref_lit}. We include Figure \ref{fig:ref_stellar_params} to demonstrate that our choice of stellar parameters and resulting abundances lie within the spread of literature values. For nine of the eleven [X/Fe] ratios, the median difference from the literature is within $\pm0.1$\,dex, comparable to the study-to-study scatter for this star. The largest offsets are for Si (+0.13\,dex), which rests on a single line in our analysis and a single literature measurement \citep{Lai2008ApJ...681.1524L}; Sr (+0.11 dex); and Na (+0.13 dex). The Na offset is driven by the strong, partly saturated Na\,D lines, which are sensitive to \teff, continuum placement and damping. Part of the Na offset also reflects the adopted solar abundance scale. We normalise to \citet{Asplund2009ARA&A..47..481A} ($\log\epsilon({\rm Na})_\odot = 6.24$, $\log\epsilon({\rm Fe})_\odot = 7.50$), whereas \citet{Fulbright2000AJ....120.1841F} and \citet{Ivans2003ApJ...592..906I} adopted \citet{Anders1989GeCoA..53..197A} ($\log\epsilon({\rm Na})_\odot = 6.33$, with $\log\epsilon({\rm Fe})_\odot = 7.52$) and \citet{Mashonkina2008AA...478..529M} derived $\log\epsilon({\rm Na})_\odot = 6.28$. Placed on our solar scale, their [Na/Fe] increase by 0.07, 0.07 and 0.04\,dex, respectively. Our Na then agrees with \citet{Fulbright2000AJ....120.1841F} and \citet{Ivans2003ApJ...592..906I} to within 0.06\,dex, with only \citet{Mashonkina2008AA...478..529M} remaining $\sim$0.2\,dex lower.
We conclude that our analysis reproduces the literature abundances of BD+03\,740 to within the typical systematic uncertainties between independent studies.

\begin{table*}
\centering
\caption{Literature analyses of BD+03\,740 used in Figure~\ref{fig:ref_stellar_params}. Parameters are those adopted by each study; the last column lists the species compared in the figure (LTE values only).}
\label{tab:ref_lit}
\begin{tabular}{lccccl}
\hline
Reference & \teff & $\log g$ & [Fe/H] & \vt & Species compared \\
 & (K) & (dex) & (dex) & (km\,s$^{-1}$) & \\
\hline
\citet{Tomkin1992AJ....104.1568T} & 6110 & 3.20 & $-$2.90 & 1.50 & [Fe/H] only \\
\citet{Fulbright2000AJ....120.1841F} & 6075 & 3.80 & $-$2.84 & 0.30 & Na\,I, Mg\,I, Ca\,I, Ba\,II \\
\citet{Carretta+2002AJ....124..481C} & 6355 & 4.00 & $-$2.70 & 1.42 & Mg\,I, Al\,I, Ca\,I, Sc\,II, Ti\,II, Cr\,I, Mn\,I, Sr\,II, Ba\,II \\
\citet{Ivans2003ApJ...592..906I}$^{\rm b}$ & 6330 & 3.55 & $-$2.75 & 1.40 & Na\,I, Mg\,I, Ca\,I, Sc\,II, Ti\,II, Cr\,I \\
\citet{Arnone2005AA...430..507A} & 6240 & 3.70 & $-$2.84 & 1.80 & Mg\,I, Ca\,I \\
\citet{Lai2008ApJ...681.1524L} & 6557 & 4.28 & $-$2.75 & 1.80 & Mg\,I, Al\,I, Si\,I, Ca\,I, Sc\,II, Ti\,II, Cr\,I, Mn\,I, Sr\,II, Ba\,II \\
\citet{Mashonkina2008AA...478..529M} & 6340 & 3.90 & $-$2.65 & 1.40 & Na\,I, Mg\,I, Ca\,I, Sr\,II, Ba\,II \\
\citet{Hosford2009AA...493..601H}$^{\rm d}$ & 6344 & 4.44 & $-$2.72 & 1.50 & [Fe/H] only \\
\citet{Boesgaard2011ApJ...743..140B} & 6030 & 3.83 & $-$2.95 & 1.50 & Mg\,I, Ti\,II \\
\citet{Roederer2018} & 6351 & 3.97 & $-$2.90 & 1.70 & [Fe/H] only \\
\citet{Cowan2020ApJ...890..119C}$^{\rm a}$ & 6351 & 3.97 & $-$2.90 & 1.70 & Sc\,II, Ti\,II, Cr\,I, Mn\,I \\
\citet{Smiljanic2021AA...646A..70S} & 6400 & 4.00 & $-$2.72 & -- & [Fe/H] only \\
\citet{Sneden2023ApJ...953...31S} & 6200 & 3.60 & $-$2.90 & 1.50 & Mg\,I, Ca\,I, Sc\,II, Ti\,II, Cr\,I, Mn\,I \\
\citet{Giribaldi2025AA...698A..11G}$^{\rm c}$ & 6388 & 3.99 & $-$2.52 & 1.22 & Mg\,I \\
\hline
\end{tabular}
\par\smallskip
\raggedright\footnotesize
$^{\rm a}$ Adopts the stellar parameters of \citet{Roederer2018}.
$^{\rm b}$ Their Model B solution; their Model A (6000\,K, $\log g = 2.80$) is not used.
$^{\rm c}$ [Fe/H] derived in NLTE; only their 1D LTE [Mg/Fe] is compared.
$^{\rm d}$ Main-sequence excitation solution shown; their photometric and subgiant solutions are also plotted in Figure~\ref{fig:ref_stellar_params}.
\end{table*}

\section{Metallicity dispersion}\label{app:feh}

\begin{figure}
\centering
\includegraphics[width=\hsize]{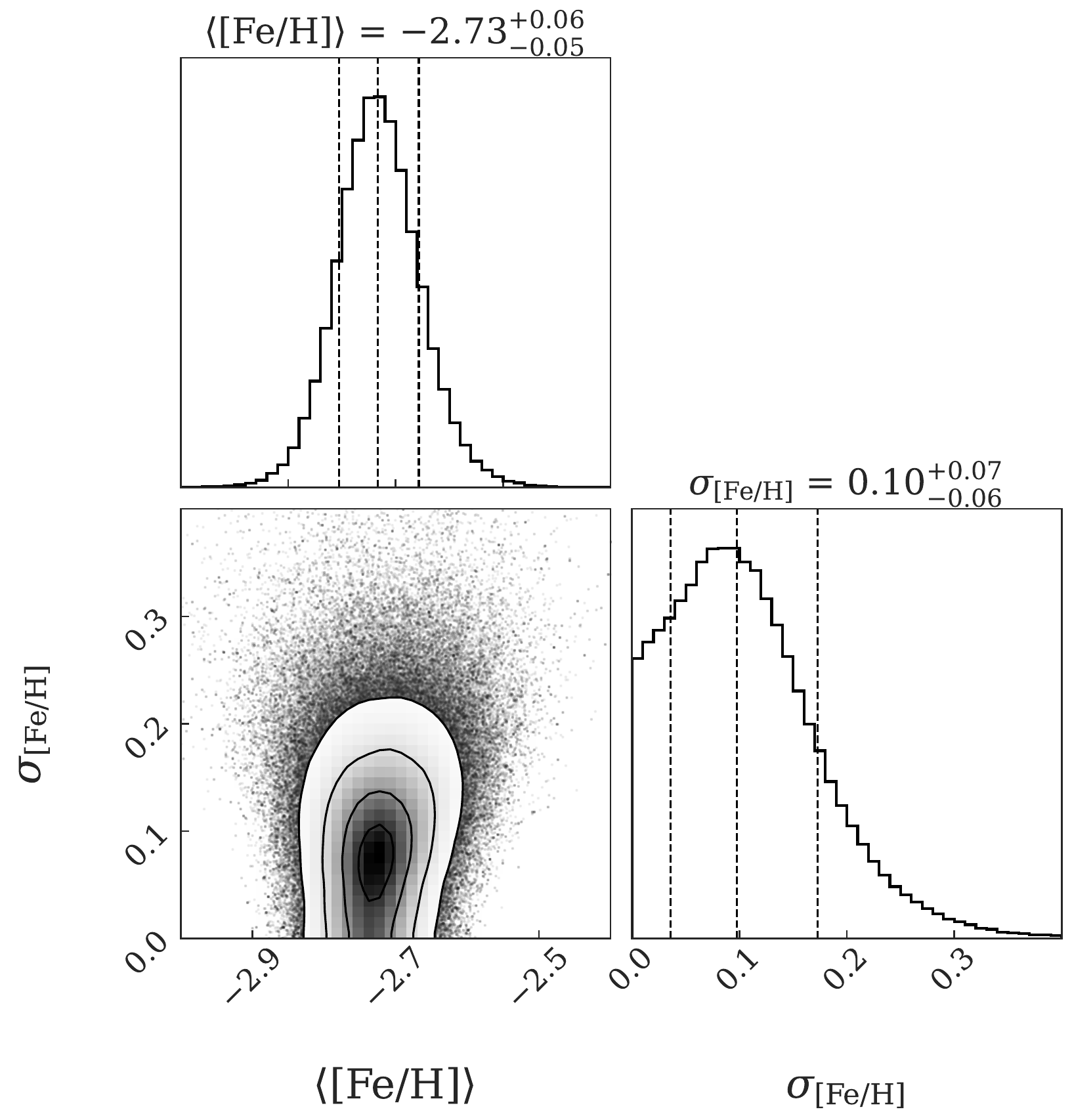}
\caption{Posterior distribution of the mean metallicity and intrinsic metallicity dispersion of \textit{Vaigai}, from the 11 MIKE stars. The dashed lines mark the median and the 16th and 84th percentiles.}
\label{fig:feh_disp}
\end{figure}

We model the [Fe/H] values of the 11 MIKE members as a single Gaussian with mean $\langle{\rm [Fe/H]}\rangle$ and intrinsic dispersion $\sigma_{\rm [Fe/H]}$, with each star's uncertainty added in quadrature. 
Star 80864 is excluded because of its low S/N. 
We sample the posterior with \texttt{emcee} \citep{2013Foreman-Mackey}, using flat priors on $\langle{\rm [Fe/H]}\rangle\in[-4,-1]$ and $\sigma_{\rm [Fe/H]}\in[0,1]$\,dex (Figure~\ref{fig:feh_disp}). 
We find $\langle{\rm [Fe/H]}\rangle = -2.73^{+0.06}_{-0.05}$ and $\sigma_{\rm [Fe/H]} = 0.10^{+0.07}_{-0.06}$\,dex. 
The dispersion is consistent with zero, with an upper limit of $\sigma_{\rm [Fe/H]}<0.23$\,dex at 95\% confidence, comparable to the typical measurement uncertainty of 0.15\,dex.

\section{Compactness versus luminosity of stellar streams}\label{app:mv-rh}

\begin{figure*}
\centering
\includegraphics[width=0.9\linewidth]{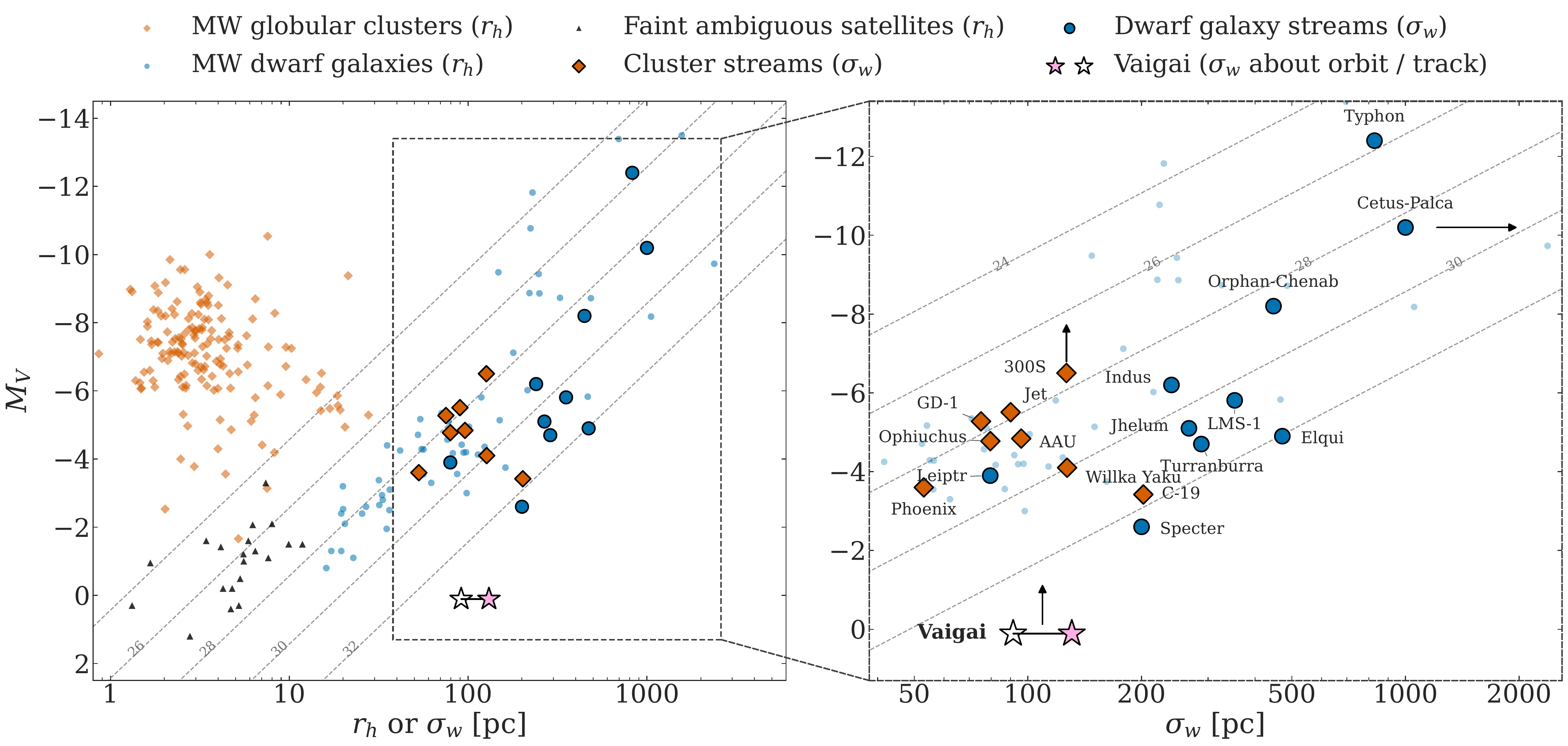}
\caption{$M_V$ versus half-light radius ($r_h$) for Milky Way globular clusters, dwarf galaxies and ambiguous satellites \citep{2025pace}, and versus stream width ($\sigma_w$) for cluster and dwarf galaxy streams \citep{2018shipp,2022li,2025bonaca,2022chandra,2022thomas,2023koposov,2022tenachi,Ibata2024}. The right panel zooms into the dashed box. Diagonal lines mark constant surface brightness (mag arcsec$^{-2}$). \textit{Vaigai}'s width is measured about the orbit (filled star) and about the track (open star); arrows denote limits. Stream widths are set by perturbations and detection techniques rather than progenitor compactness, and stream $M_V$ are lower limits, since usually only part of the CMD is sampled. Therefore, width versus luminosity is not as informative of the progenitor type as velocity and metallicity dispersion.}
\label{fig:mv-rh}
\end{figure*}

Figure~\ref{fig:mv-rh} places \textit{Vaigai} among intact Milky Way satellites and other streams in luminosity and size, using the stream width $\sigma_w$ as the analogue of the half-light radius $r_h$. 
We estimate \textit{Vaigai}'s $M_V = +0.1\pm0.2$ by normalising the best-fitting isochrone, with a \citet{2001kroupa} IMF, to the number of members brighter than $G_0 = 17.5$ (Section~\ref{subsec:cmd}). 
This is a lower limit on its luminosity, because only the detected part of the stream is counted. 
\textit{Vaigai}'s width is $90^{+8}_{-10}$\,pc about its track and $\sim$120\,pc about its orbit. 
Both values are comparable to those of other cluster streams, but streams of both classes overlap in this plane and, unlike intact systems, do not follow the separate $r_h$ sequences of globular clusters and dwarf galaxies. 
Stream widths depend on the orbit, the orbital phase and external perturbations as much as on the size of the progenitor, and stream luminosities are usually lower limits. 
We therefore recommend using velocity and metallicity dispersions (Figure~\ref{fig:gc-dg}), not luminosity and width, to classify a stellar stream's progenitor.

\section{Abundances and NLTE corrections}\label{app:nlte}

\begin{table*}
\centering
\caption{LTE abundances of the Vaigai stars and BD+03\,740, with NLTE corrections. For each species, the rows give [Fe/H] or [X/Fe] in LTE, its uncertainty $\sigma$, the NLTE correction to the abundance of that species, $\Delta_{\rm NLTE} = \log\epsilon_{\rm NLTE} - \log\epsilon_{\rm LTE}$, and the number of lines $N$. The [Fe/H] uncertainties include the propagated stellar-parameter uncertainties \citep{2020ji}. Neutral species are given relative to Fe\,\textsc{i} and ionised species relative to Fe\,\textsc{ii}; NLTE [X/Fe] follow from $\Delta_{\rm NLTE}$ of X and of Fe. Solar abundances are from \citet{Asplund2009ARA&A..47..481A}.}
\label{tab:abundances_nlte}
\footnotesize
\setlength{\tabcolsep}{4pt}
\begin{tabular}{lcccccccccccc}
\hline\hline
 & 9680 & 3952 & 1392 & 5504 & 8640 & 8336 & 9968 & 4608 & 5872 & 4160 & 2336 & BD+03\,740 \\
\hline
[Fe/H] & $-2.93$ & $-2.85$ & $-2.63$ & $-2.64$ & $-2.53$ & $-2.53$ & $-2.67$ & $-2.50$ & $-2.84$ & $-2.68$ & $-2.94$ & $-2.75$ \\
\quad $\sigma$ & 0.13 & 0.15 & 0.14 & 0.18 & 0.18 & 0.16 & 0.16 & 0.15 & 0.13 & 0.15 & 0.11 & 0.07 \\
\quad $\Delta_{\rm NLTE}$ & $+0.13$ & $+0.13$ & $+0.05$ & $+0.34$ & $+0.34$ & $+0.05$ & $+0.05$ & $+0.03$ & $+0.04$ & $+0.03$ & $+0.05$ & $+0.13$ \\
\quad $N$ & 28 & 38 & 33 & 23 & 18 & 31 & 25 & 27 & 25 & 25 & 38 & 43 \\[2pt]
[Na\,\textsc{i}/Fe] & $+0.19$ & $-0.06$ & $+0.49$ & $+0.44$ & $+0.39$ & $+0.20$ & $-0.06$ & $+0.04$ & $+0.17$ & $+0.24$ & $+0.12$ & $-0.13$ \\
\quad $\sigma$ & 0.08 & 0.11 & 0.14 & 0.21 & 0.20 & 0.15 & 0.16 & 0.14 & 0.14 & 0.19 & 0.09 & 0.07 \\
\quad $\Delta_{\rm NLTE}$ & $-0.18$ & $-0.12$ & $-0.38$ & $-0.38$ & $-0.38$ & $-0.29$ & $-0.17$ & $-0.22$ & $-0.21$ & $-0.27$ & $-0.15$ & $-0.14$ \\
\quad $N$ & 2 & 2 & 2 & 2 & 2 & 2 & 2 & 2 & 2 & 2 & 2 & 2 \\[2pt]
[Mg\,\textsc{i}/Fe] & $+0.44$ & $+0.29$ & $+0.34$ & $+0.39$ & $+0.29$ & $+0.36$ & $+0.34$ & $+0.35$ & $+0.34$ & $+0.35$ & $+0.36$ & $+0.28$ \\
\quad $\sigma$ & 0.05 & 0.05 & 0.08 & 0.09 & 0.08 & 0.08 & 0.08 & 0.07 & 0.08 & 0.07 & 0.05 & 0.04 \\
\quad $\Delta_{\rm NLTE}$ & $+0.08$ & $+0.08$ & $+0.04$ & $+0.05$ & $+0.04$ & $+0.04$ & $+0.05$ & $+0.03$ & $+0.04$ & $+0.03$ & $+0.06$ & $+0.07$ \\
\quad $N$ & 7 & 5 & 7 & 6 & 6 & 5 & 6 & 7 & 5 & 6 & 7 & 7 \\[2pt]
[Al\,\textsc{i}/Fe] & $-0.55$ & $-0.76$ & $-0.56$ & $+0.05$ & $-0.27$ & $-0.51$ & $-0.84$ & $-0.67$ & $-0.49$ & $-0.57$ & $-0.71$ & $-0.69$ \\
\quad $\sigma$ & 0.17 & 0.12 & 0.26 & 0.73 & 0.36 & 0.17 & 0.36 & 0.34 & 0.38 & 0.17 & 0.11 & 0.09 \\
\quad $\Delta_{\rm NLTE}$ & $+0.41$ & $+0.40$ & $+0.41$ & $+0.40$ & $+0.42$ & $+0.42$ & $+0.40$ & $+0.37$ & $+0.39$ & $+0.38$ & $+0.41$ & $+0.48$ \\
\quad $N$ & 2 & 2 & 2 & 2 & 2 & 2 & 2 & 2 & 2 & 2 & 2 & 2 \\[2pt]
[Si\,\textsc{i}/Fe] & $+0.42$ & $+0.23$ & $+0.71$ & $+0.52$ & $+0.58$ & $+0.64$ & $+0.48$ & $+0.58$ & $+0.52$ & $+0.47$ & $+0.57$ & $+0.21$ \\
\quad $\sigma$ & 0.17 & 0.15 & 0.45 & 0.51 & 0.51 & 0.51 & 0.51 & 0.33 & 0.30 & 0.35 & 0.15 & 0.15 \\
\quad $\Delta_{\rm NLTE}$ & $+0.38$ & $+0.41$ & $+0.06$ & $+0.09$ & $+0.08$ & $+0.05$ & $+0.06$ & $+0.02$ & $+0.02$ & $+0.01$ & $+0.01$ & $+0.38$ \\
\quad $N$ & 1 & 1 & 1 & 1 & 1 & 1 & 1 & 1 & 1 & 1 & 1 & 1 \\[2pt]
[Ca\,\textsc{i}/Fe] & $+0.47$ & $+0.39$ & $+0.32$ & $+0.40$ & $+0.38$ & $+0.48$ & $+0.34$ & $+0.34$ & $+0.38$ & $+0.33$ & $+0.34$ & $+0.42$ \\
\quad $\sigma$ & 0.07 & 0.04 & 0.08 & 0.09 & 0.08 & 0.08 & 0.10 & 0.06 & 0.08 & 0.08 & 0.05 & 0.04 \\
\quad $\Delta_{\rm NLTE}$ & -- & -- & $+0.05$ & $+0.06$ & $+0.06$ & -- & $+0.06$ & $+0.04$ & $+0.06$ & $+0.05$ & $+0.14$ & -- \\
\quad $N$ & 6 & 8 & 5 & 4 & 6 & 6 & 5 & 7 & 4 & 4 & 7 & 9 \\[2pt]
[Sc\,\textsc{ii}/Fe] & $+0.61$ & $+0.23$ & $+0.22$ & $+0.06$ & $+0.30$ & $+0.29$ & $-0.02$ & $+0.29$ & $+0.29$ & $+0.12$ & $+0.05$ & $+0.22$ \\
\quad $\sigma$ & 0.15 & 0.15 & 0.25 & 0.40 & 0.44 & 0.34 & 0.45 & 0.36 & 0.24 & 0.29 & 0.15 & 0.15 \\
\quad $\Delta_{\rm NLTE}$ & -- & -- & -- & -- & -- & -- & -- & -- & -- & -- & -- & -- \\
\quad $N$ & 1 & 1 & 1 & 1 & 1 & 1 & 1 & 1 & 1 & 1 & 1 & 1 \\[2pt]
[Ti\,\textsc{ii}/Fe] & $+0.56$ & $+0.44$ & $+0.29$ & $+0.40$ & $+0.41$ & $+0.27$ & $+0.14$ & $+0.45$ & $+0.44$ & $+0.36$ & $+0.43$ & $+0.48$ \\
\quad $\sigma$ & 0.04 & 0.04 & 0.06 & 0.10 & 0.13 & 0.08 & 0.10 & 0.08 & 0.05 & 0.09 & 0.04 & 0.03 \\
\quad $\Delta_{\rm NLTE}$ & $+0.04$ & $+0.03$ & $+0.01$ & $+0.02$ & $+0.01$ & $+0.01$ & $+0.02$ & $+0.01$ & $+0.03$ & $+0.02$ & $+0.04$ & $+0.03$ \\
\quad $N$ & 6 & 7 & 7 & 7 & 5 & 6 & 6 & 8 & 6 & 5 & 7 & 10 \\[2pt]
[Cr\,\textsc{i}/Fe] & $-0.06$ & $-0.05$ & $-0.11$ & $-0.26$ & $-0.19$ & $-0.02$ & $-0.16$ & $-0.18$ & $-0.10$ & $-0.17$ & $-0.33$ & $-0.12$ \\
\quad $\sigma$ & 0.06 & 0.06 & 0.10 & 0.22 & 0.16 & 0.13 & 0.27 & 0.10 & 0.09 & 0.11 & 0.07 & 0.06 \\
\quad $\Delta_{\rm NLTE}$ & $+0.54$ & $+0.54$ & $+0.41$ & $+0.43$ & $+0.42$ & $+0.40$ & $+0.43$ & $+0.36$ & $+0.45$ & $+0.41$ & $+0.49$ & $+0.53$ \\
\quad $N$ & 3 & 3 & 3 & 3 & 3 & 3 & 3 & 3 & 3 & 3 & 3 & 3 \\[2pt]
[Mn\,\textsc{i}/Fe] & $-0.36$ & $-0.32$ & $-0.31$ & $-0.51$ & $-0.47$ & $-0.23$ & $-0.30$ & $-0.24$ & $-0.44$ & $-0.59$ & $-0.61$ & $-0.48$ \\
\quad $\sigma$ & 0.12 & 0.09 & 0.23 & 0.50 & 0.29 & 0.27 & 0.36 & 0.26 & 0.18 & 0.24 & 0.11 & 0.07 \\
\quad $\Delta_{\rm NLTE}$ & $+0.60$ & $+0.58$ & $+0.24$ & $+0.28$ & $+0.27$ & $+0.22$ & $+0.24$ & $+0.13$ & $+0.18$ & $+0.14$ & $+0.19$ & $+0.57$ \\
\quad $N$ & 3 & 3 & 3 & 3 & 3 & 3 & 2 & 3 & 3 & 3 & 3 & 3 \\[2pt]
[Sr\,\textsc{ii}/Fe] & $+1.03$ & $+0.14$ & $-0.08$ & $-0.06$ & $+0.13$ & $+0.04$ & $-0.50$ & $+0.28$ & $+0.36$ & $+0.27$ & $+0.15$ & $-0.13$ \\
\quad $\sigma$ & 0.11 & 0.09 & 0.30 & 0.36 & 0.36 & 0.36 & 0.36 & 0.35 & 0.26 & 0.32 & 0.14 & 0.08 \\
\quad $\Delta_{\rm NLTE}$ & -- & -- & $+0.04$ & $+0.03$ & $-0.05$ & $-0.04$ & $+0.09$ & $-0.07$ & $-0.03$ & $-0.06$ & $+0.03$ & $+0.06$ \\
\quad $N$ & 2 & 2 & 2 & 2 & 2 & 2 & 2 & 2 & 2 & 2 & 2 & 2 \\[2pt]
[Ba\,\textsc{ii}/Fe] & $+2.24$ & $-0.46$ & $-0.11$ & $-0.24$ & $-0.26$ & $-0.25$ & $+0.03$ & $-0.15$ & $+0.00$ & $-0.34$ & $-0.30$ & $-0.56$ \\
\quad $\sigma$ & 0.06 & 0.21 & 0.24 & 0.32 & 0.49 & 0.27 & 0.32 & 0.51 & 0.22 & 0.25 & 0.14 & 0.15 \\
\quad $\Delta_{\rm NLTE}$ & -- & -- & $+0.11$ & $+0.12$ & $+0.12$ & $+0.10$ & $+0.08$ & $+0.08$ & $+0.10$ & $+0.10$ & $+0.12$ & $+0.19$ \\
\quad $N$ & 5 & 1 & 1 & 2 & 1 & 1 & 1 & 1 & 1 & 1 & 2 & 1 \\[2pt]
\hline
\end{tabular}
\end{table*}

Table~\ref{tab:abundances_nlte} lists our LTE abundances, NLTE corrections and the number of lines used. Line abundances come from equivalent widths or spectral synthesis when necessary. Species abundances are weighted means with weights $w = 1/(\sigma_{\rm line}^2 + 0.10^2)$. Uncertainties are the larger of $(\sum w)^{-1/2}$ and the line-to-line scatter divided by $\sqrt{N}$, with a floor of 0.15\,dex for single-line species. Uncertainties on \feh include propagated stellar-parameter uncertainties following \citet{2020ji}.

\begin{figure*}
\centering
\includegraphics[width=\hsize]{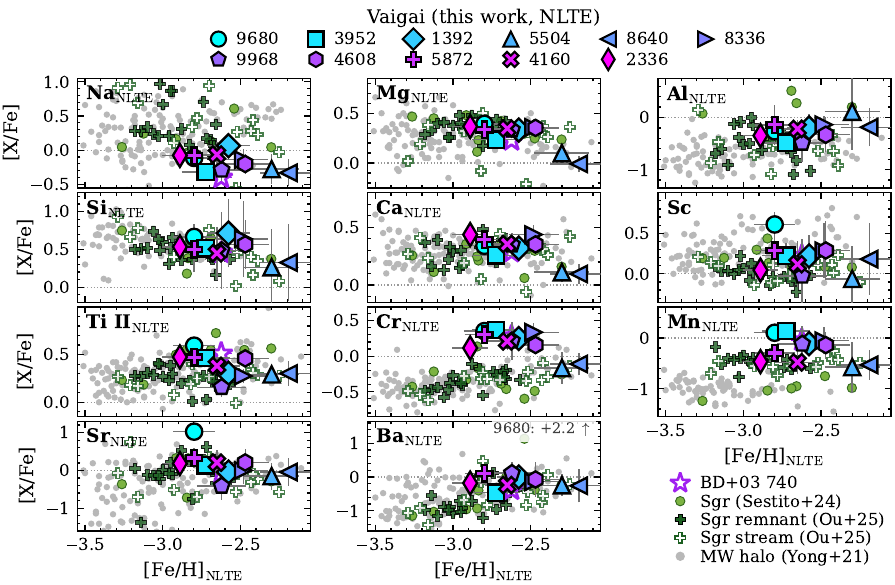}
\caption{
Same as Figure \ref{fig:grid_elements} but with NLTE-corrected abundances. We note that the NLiTE grids do not have ScII corrections, so we show their LTE abundance here. Additionally, some other elements fall outside of the grid (see Table \ref{tab:abundances_nlte}) and we plot their LTE abundances as well.}
\label{fig:grid_elements_NLTE}
\end{figure*}

We provide a version of Figure \ref{fig:grid_elements} with our NLTE corrections implemented for completeness. However, this introduces artificial offsets relative to the comparison samples in \cite{Sestito+2024A&A...689A.201S}, \cite{Ou+2025AJ....169..279O}, and \cite{Yong2021MNRAS.507.4102Y}, which do not have NLTE-corrected abundances publicly available. NLTE corrections were computed with NLiTE \citep{2025Koutsouridou}. For \ion{Fe}{i}, the 3D NLTE grid of \citet{Amarsi2022A&A...668A..68A} covers only part of our parameter space: two stars (5504 and 8640) lie within it, where it predicts corrections of $+0.34$,dex, whereas the remaining stars fall outside that grid and receive 1D NLTE corrections of $+0.03$ to $+0.13$,dex. As a result, the NLTE-corrected abundances (Figure~\ref{fig:grid_elements_NLTE}) show an apparent `$\alpha$-knee', with 5504 and 8640 shifted to higher [Fe/H] and lower [X/Fe] by $\sim$0.3 dex, where 3D NLTE corrections available across the full parameter range, we would expect the remaining stars to shift by a similar amount, placing the whole sample on a common, slightly more metal-rich scale.

\section{Comparison of \textit{Vaigai} with Sgr N-body simulation in a time evolving MW--LMC potential}\label{app:nbody}

\begin{figure}
    \centering
    \includegraphics[width=\linewidth]{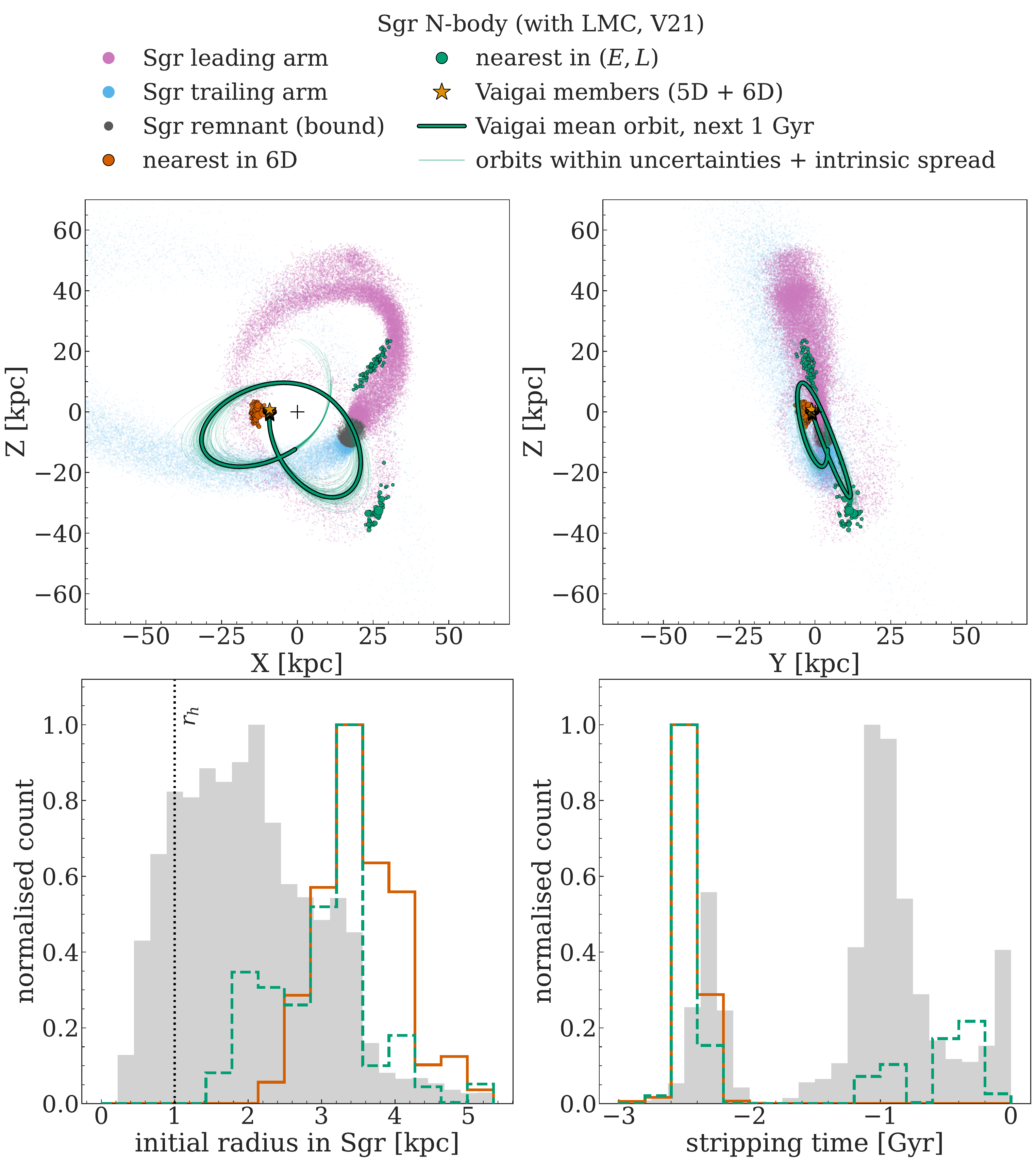}
    \caption{As Figure~\ref{fig:nbody_nolmc}, for the \citet{2021Vasiliev} model including the LMC. This model has few particles near the Sun. The nearest particles in 6D still point to stripping $\sim$2.5\,Gyr ago from the outskirts of Sgr. The nearest particles in $(E,\mathbf{L})$ include fewer low-energy particles and some recently stripped stars in the present-day leading arm, but the older stripped population matches \textit{Vaigai} more closely. The model is tuned to the present-day arms during the LMC's infall and starts only 3\,Gyr ago, so it likely puts too little early-stripped debris deeper in the Galaxy; a longer run would probably match \textit{Vaigai} better.}
    \label{fig:nbody_lmc}
\end{figure}

In the \citet{2021Vasiliev} model that includes the LMC (Figure~\ref{fig:nbody_lmc}), the comparison with Sgr debris gives the same picture as without the LMC, but with a weaker match. 
The nearest particle lies at $4.1\sigma$ from \textit{Vaigai} in $(E,\mathbf{L})$, compared with $0.6\sigma$ without the LMC, and no stripped particle comes within 3\,kpc of the Sun, so the 6D match is poorer as well. 
The \textit{Vaigai}-like particles are again leading-arm debris stripped $\sim$2.4\,Gyr ago from initial radii of $\sim$3--3.5\,kpc in Sgr. 
The weaker match arises because the first simulated pericentre of Sgr occurs later and further out in this model (2.4\,Gyr ago at 23\,kpc, compared with 2.6\,Gyr ago at 20\,kpc without the LMC), so less deeply bound debris is produced and it has had less time to spread. 
Since the simulation starts only 3\,Gyr ago, \textit{Vaigai} could instead have been stripped during an earlier pericentric passage, which is not modelled.

\section{Metallicity distribution of the Sgr stream}\label{app:sgr-mdf}

\begin{figure}
\centering
\includegraphics[width=\hsize]{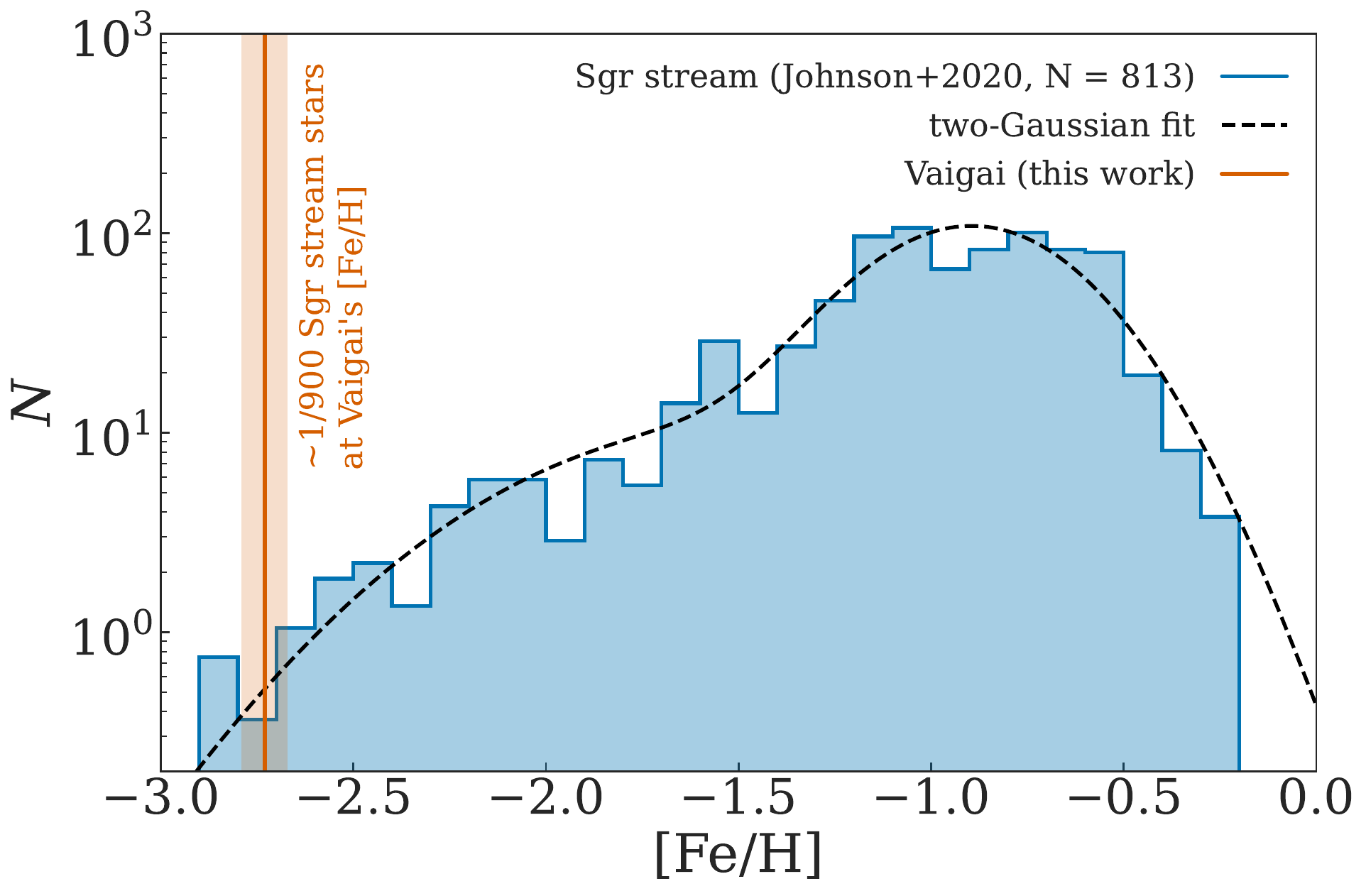}
\caption{Metallicity distribution of the Sgr stream from the H3 survey, reweighted for the survey selection function \citep{2020johnson}, with a two-Gaussian fit (dashed). The vertical line and band mark \textit{Vaigai}'s mean [Fe/H] and its uncertainty.}
\label{fig:sgr_mdf}
\end{figure}

To assess how common \textit{Vaigai}-like metallicities are in Sgr, we compare its mean [Fe/H] with the metallicity distribution of the Sgr stream from the H3 survey \citep{2020johnson}, which selects targets by magnitude and parallax alone and is reweighted for its selection function (Figure~\ref{fig:sgr_mdf}). 
Only $\sim$0.1 per cent of Sgr stream stars (1 in $\sim$800--950) are more metal-poor than \textit{Vaigai} ($[{\rm Fe/H}] = -2.73$). 
\textit{Vaigai} therefore belongs to the rare, most metal-poor tail of Sgr.

\section{Age--metallicity relation of Sgr globular clusters}\label{app:amr}

\begin{figure}
\centering
\includegraphics[width=\linewidth]{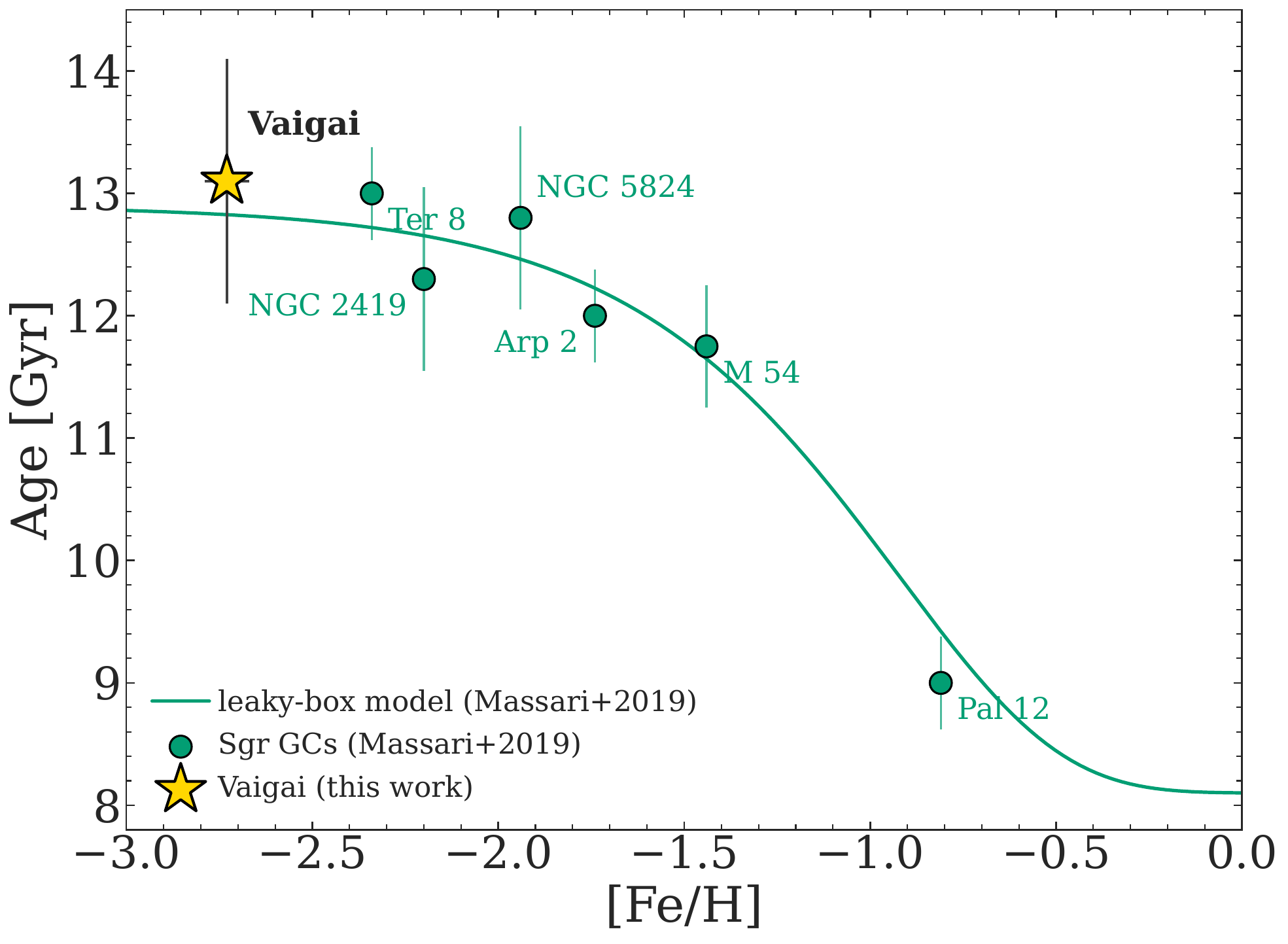}
\caption{Age--metallicity relation of the globular clusters associated with Sgr \citep{2019massari}, with ages from \citet{2010forbes} and \citet{2013vandenberg} and [Fe/H] on the \citet{2009carretta} scale. The line is the leaky-box chemical evolution model for Sgr from \citet{2019massari}. \textit{Vaigai} (star) lies on the extension of the relation to its oldest, most metal-poor end.}
\label{fig:amr}
\end{figure}

Following \citet{2019massari}, we compare \textit{Vaigai} with the age--metallicity relation of the Sgr globular clusters (Figure~\ref{fig:amr}). 
At \textit{Vaigai}'s metallicity ($[{\rm Fe/H}] = -2.73$), the leaky-box model of \cite{2019massari} predicts an age of $\sim$12.8\,Gyr, in agreement with its CMD age of $12.9\pm1.1$\,Gyr. 
\textit{Vaigai} thus extends the Sgr cluster sequence by $\sim$0.5\,dex to lower metallicity. 
At these old ages, however, the relation is nearly flat and similar to that of in-situ and other accreted clusters, so this agreement is consistent with, but does not on its own demonstrate a Sgr origin.

\section{Metallicities of intact clusters and cluster streams}\label{gc-vs-streams}

\begin{figure}
\centering
\includegraphics[width=\linewidth]{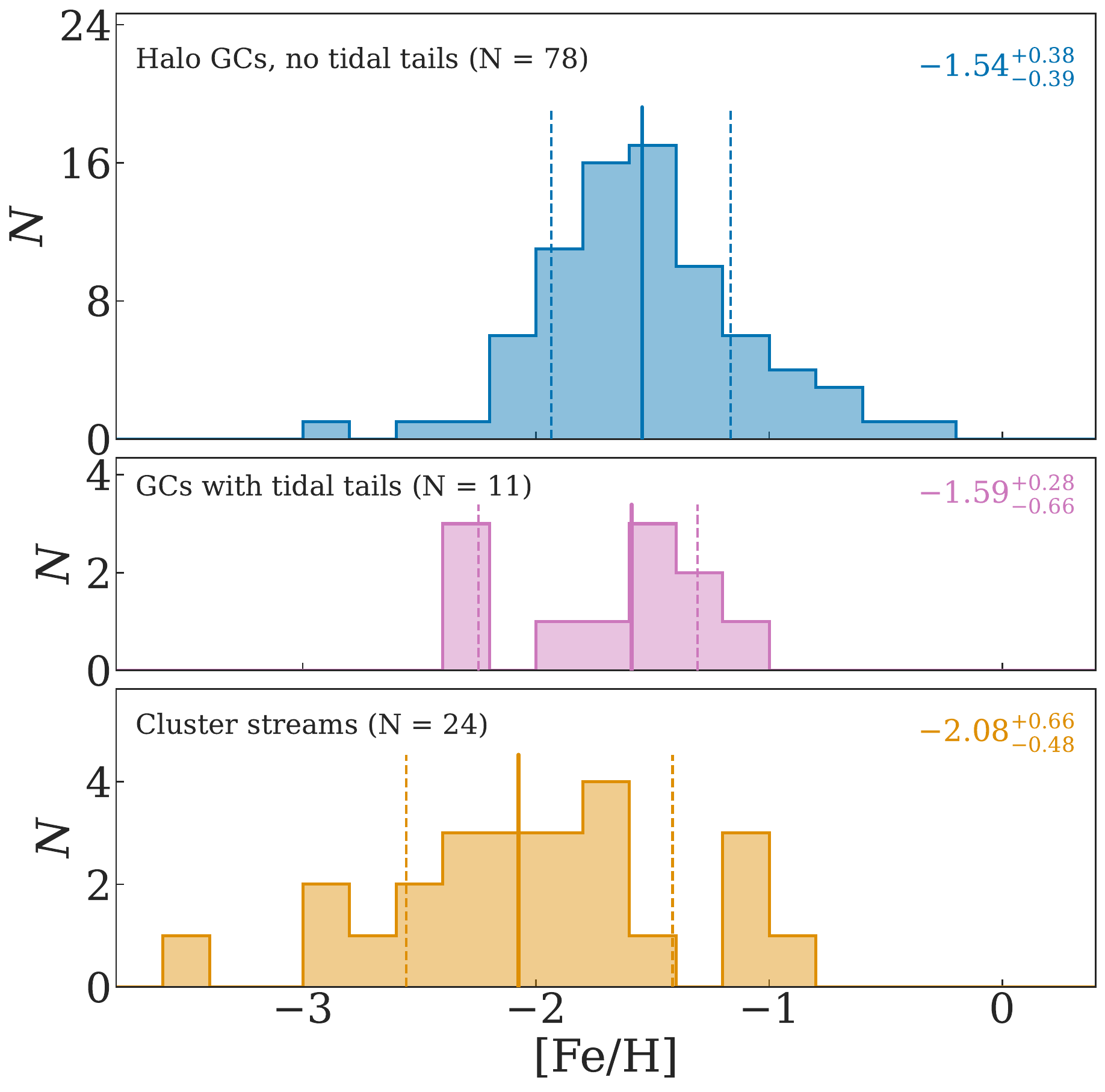}
\caption{Metallicity distributions of accreted halo globular clusters \citep{2010harris} without (top) and with (middle) tidal tails \citep{2025bonaca}, and of cluster streams (bottom; \citealt{Ibata2024}, width less than 100 pc + C-19 stream). Solid and dashed lines mark the median and 16th--84th percentiles. Cluster streams are $\sim$0.5\,dex more metal-poor than intact clusters, so the most metal-poor clusters are preferentially disrupted, consistent with \textit{Vaigai}'s low metallicity compared to its metallicities of the clusters in its host, Sgr dSph.}
\label{fig:accreted-gc-mdf}
\end{figure}

Figure~\ref{fig:accreted-gc-mdf} compares the metallicity distributions of Milky Way globular clusters \citep{2010harris} and of cluster streams \citep{Ibata2024,2025bonaca}. 
We remove clusters that \citet{2019massari} assign to the disc or bulge, and cluster streams on disc-like orbits ($z_{max}<$3), so the comparison is restricted to the halo population, which is largely accreted. 
Clusters with tidal tails are taken from \citet{2025bonaca}. 
Cluster streams are the streams of \citet{2025bonaca} with spectroscopic follow-up and widths below 100\,pc (together with the most metal-poor C-19 stream), with mean [Fe/H] from \citet{Ibata2024}. 
Intact halo clusters have a median $[{\rm Fe/H}] = -1.54$ (16th--84th percentiles $-1.93$ to $-1.17$; 78 clusters), and clusters with tidal tails are similar ($-1.59$; 11 clusters). 
Cluster streams are $\sim$0.5\,dex more metal-poor, with a median of $-2.08$ ($-2.56$ to $-1.41$; 24 streams). 
This suggests that the most metal-poor clusters, which are also the oldest, have preferentially been disrupted and are therefore under-represented in the surviving cluster population. 

\end{appendix}

\end{document}